\documentclass[12pt,a4paper,reqno]{amsart}
\usepackage[T1]{fontenc}
\usepackage{lmodern}
\usepackage{fullpage}
\usepackage{amsmath,amssymb,amsthm,mathtools}
\usepackage{microtype,booktabs,array,graphicx,placeins,tabularx,float}
\usepackage{tikz}
\usetikzlibrary{calc,arrows.meta,patterns,positioning}
\usepackage[colorlinks=true,urlcolor=cyan,linkcolor=blue,citecolor=magenta]{hyperref}
\usepackage[numbers]{natbib}
\usepackage[all]{hypcap}
\newcommand*{\doi}[1]{\href{https://doi.org/#1}{\nolinkurl{doi:#1}}}

\hypersetup{pdftitle={The VC-dimension of vertex-bounded polytopes},pdfauthor={Daniel Kalmanovich and Aryeh Kontorovich}}

\newtheorem{theorem}{Theorem}[section]
\newtheorem{proposition}[theorem]{Proposition}
\newtheorem{lemma}[theorem]{Lemma}
\newtheorem{corollary}[theorem]{Corollary}
\theoremstyle{remark}
\newtheorem*{example}{Example}
\newtheorem*{unnumberedremark}{Remark}
\newcommand{\R}{\mathbb R}
\newcommand{\conv}{\operatorname{conv}}
\newcommand{\interior}{\operatorname{int}}
\newcommand{\VC}{\operatorname{VCdim}}
\newcommand{\cP}{\mathcal P}
\newcommand{\cF}{\mathcal F}
\newcommand{\ip}[2]{\langle #1,#2\rangle}
\newcommand{\bits}{\{0,1\}}

\newcolumntype{P}[1]{>{\raggedright\arraybackslash}p{#1}}
\newcolumntype{Y}{>{\raggedright\arraybackslash}X}
\newenvironment{roadtable}[2]{%
  \begin{table}[H]\centering\small
  \setlength{\belowcaptionskip}{6pt}%
  \caption{#1}\label{#2}
  \setlength{\tabcolsep}{4pt}\renewcommand{\arraystretch}{1.16}%
}{\end{table}}
\title{The VC-dimension of vertex-bounded polytopes}

\author{Daniel Kalmanovich}
\address{Department of Computer Science, Ariel University, Israel} 
\email{danielk@ariel.ac.il}
\urladdr{https://danielkalmanovich.wixsite.com/website}

\author{Aryeh Kontorovich}
\address{Stein Faculty of Computer and Information Science, Ben-Gurion University of the Negev, Israel} 
\email{karyeh@cs.bgu.ac.il}
\thanks{A.K. was supported by the Israel Science Foundation (ISF 581/25) and the Binational Science Foundation (BSF 2024243).}

\begin{document}

\begin{abstract}
We determine, up to universal constants, the VC-dimension $V(d,k)$ of
full-dimensional polytopes in $\R^d$ with at most $k$ vertices:
\[
 V(d,k)\asymp dk\log_2\binom{k}{d},
 \qquad d\ge 4,\quad k\ge d+1.
\]
This resolves the open problem posed by Kupavskii (Combinatorica, 2020).

Our lower-bound constructions depend on the \emph{vertex excess} $k-d$.
For bounded excess, we use permutations and grid rectangles to construct
a set shattered by $d$-simplices. The grid construction also gives the large-excess
bound for $4\le d<64$. For intermediate excess and the remaining
large-excess cases, we use deformed products and polarity to construct a polytope whose
translates shatter a set of points. We enlarge this set twice. First, we
construct a larger polytope whose translates can select subsets
independently in several copies of the set. We then use this polytope as
a common base for several pyramids, so that each apex can select a subset
in its own copy of the enlarged set.

We attain the lower bound for $V(d,k)$ even for convex hulls of $k$
listed points with $\lfloor k/2\rfloor$ of them fixed and each remaining
point confined to its own fixed horizontal hyperplane. The upper bound
refines Kupavskii's determinant count.
\end{abstract}
\maketitle

\section{Introduction}\label{sec:introduction}
Let $\cP_{d,k}$ be the class of $d$-dimensional convex polytopes in $\R^d$ with at most $k$ vertices, where $k\ge d+1$. A finite set $X\subset\R^d$ is \emph{shattered by $\cP_{d,k}$} if every $Y\subseteq X$ is of the form $P\cap X$ for some $P\in\cP_{d,k}$. Prescribing $Y$ gives a \emph{labeling} of $X$ in which the points of $Y$ are positive and the others negative. A realization is \emph{strict} if every positive point lies in the interior of the realizing polytope. The \emph{VC-dimension} $V(d,k)=\VC(\cP_{d,k})$ is the supremum of $|X|$ over all such shattered sets.

Long and Warmuth~\cite[Section~5]{LW} asked whether this measure of classification complexity~\cite{BEHW} is polynomial in $d$ and $k$. Kupavskii~\cite[Theorem~2 and pp.~872--873]{Kupavskii} proved the upper bound $8d^2k\log_2 k$ and, for $k\ge2d\ge4$, the lower bound $dk/3$. He asked for the sharp order of the VC-dimension in the two parameters~\cite[p.~873]{Kupavskii}. His bounds leave open even the rate at $k=2d$. All logarithms are to base two, $e$ denotes the base of the natural logarithm, $[n]=\{1,\ldots,n\}$, and $\asymp$ denotes equivalence up to absolute multiplicative constants.

\begin{theorem}\label{thm:main}
For integers $d\ge4$ and $k\ge d+1$,
\[
 2^{-18}dk\log\binom{k}{d}\ \le\ V(d,k)\ \le\ 8dk\log\binom{k}{d}.
\]
There is a set of at least $2^{-18}dk\log\binom{k}{d}$ points whose every labeling admits a strict realization in $\cP_{d,k}$.
\end{theorem}

Write $s=k-d$ for the \emph{excess} of the number of vertices over the dimension. The least possible excess is one, when every admissible polytope is a simplex.
\begin{corollary}\label{cor:regimes}
For $d\ge4$,
\begin{align*}
 V(d,d+s)&\asymp d^2s\log(ed/s), &&1\le s\le d,\\
 V(d,k)&\asymp kd^2\log(ek/d),  &&k\ge2d.
\end{align*}
\end{corollary}
\begin{proof}
For $1\le j\le k/2$, the bounds $(k/j)^j\le\binom{k}{j}\le(ek/j)^j$ give $\log\binom{k}{j}\asymp j\log(ek/j)$.
When $s=k-d\le d$, use $\binom{k}{d}=\binom{k}{s}$ and take $j=s$, observing that $d\le k\le 2d$. When $k\ge 2d$, take $j=d$. The two estimates follow from Theorem~\ref{thm:main}.
\end{proof}

Kupavskii's Theorem~2 is stated for polytopes in $\R^d$ with at most
$k$ vertices~\cite[p.~870]{Kupavskii}. If this includes polytopes in
proper affine subspaces, the answer changes for small excess. Write
$W(d,k)$ for the VC-dimension of this larger class, with membership
in the polytope defining the positive points as usual.

\begin{corollary}\label{cor:all-affine-dimensions}
For $d\ge4$ and $k\ge d+1$,
\[
 W(d,k)\asymp kd^2\log(ek/d).
\]
In particular, $W(d,d+1)\asymp d^3$.
\end{corollary}
\begin{proof}
Let $P$ be a polytope with at most $k$ vertices and $X$ a finite test set.
Choose $\varepsilon>0$ so that the $\varepsilon$-neighborhood of $P$ misses
$X\setminus P$. Replace one vertex $v$ of $P$ by the $d+1$ vertices of a
$d$-simplex containing $v$ and contained in the ball of radius $\varepsilon$
about $v$. The new hull contains $P$ and lies in its convex
$\varepsilon$-neighborhood, so its intersection with $X$ is $P\cap X$.
It is full-dimensional and has at most $k+d$ vertices.
Thus $W(d,k)\le V(d,k+d)$.
Since $2d\le k+d\le2k$, Corollary~\ref{cor:regimes} gives the upper bound.

For $d\ge8$, take $r=\lfloor d/2\rfloor$ and embed the shattered set
and its realizing polytopes in a fixed $r$-flat in $\R^d$. Then
$W(d,k)\ge V(r,k)$. As $r\ge4$ and $k\ge2r$, Corollary~\ref{cor:regimes}
gives $V(r,k)\asymp kr^2\log(ek/r)\asymp kd^2\log(ek/d)$. For
$4\le d\le7$, Proposition~\ref{prop:four} gives
$W(d,k)\ge V(4,k)\ge k\log k/64$, which suffices throughout this
bounded range of dimensions.
\end{proof}

For fixed $s$, Corollary~\ref{cor:regimes} gives $V(d,d+s)\asymp d^2\log d$. At $k=2d$ the order is $d^3$, ruling out a bound of the form $Ckd\log(kd)$ with an absolute $C$. For each fixed $d\ge4$ the growth in $k$ is of order $k\log k$. Dimension $4$ is the first dimension with this growth. For the admissible $k$ in dimensions $1$ through $3$, Section~\ref{sec:low} gives
\[
 V(1,k)=2,\qquad V(2,k)=2k+1,\qquad 3k\le V(3,k)\le8k-16.
\]

\subsection{Construction of the lower bounds}\label{sec:roadmap}

\subsubsection*{Bounded excess.}
When $k-d$ is bounded, it suffices to construct a set of order $d^2\log d$
points in $\R^d$ shattered by $d$-simplices. This order already follows
from the lower bound of Csik\'os, Mustafa, and Kupavskii for intersections
of $d$ halfspaces~\cite[Theorem~1(b)]{CMK} and the simplex completion
in Lemma~\ref{lem:simplexcompletion} below. The matching upper bound
follows from the bound for intersections of $d+1$ halfspaces~\cite[Lemma~3.2.3]{BEHW}.
Our construction gives the explicit constant in Proposition~\ref{prop:simplex}.
We also use its rectangles for the four-dimensional and prescribed-height
bounds. We start with a set of order $d\log d$ points in $\R^4$ shattered
by intersections of at most $d$ halfspaces. Next, we place $\lfloor d/4\rfloor$ copies in
separate coordinate subspaces of $\R^d$. Each halfspace can cut all the
copies at once, since the components of its normal in the different
coordinate subspaces can be chosen independently. Thus at most $d$
halfspaces suffice to select any subset of the resulting points. We can
then replace each such intersection by a $d$-simplex containing exactly
the same points of the set. Table~\ref{tab:road-bounded} gives the steps
of the construction and indicates where each is proved.

\subsubsection*{Intermediate and large excess.}
We start with a pair of polytopes, the first of which can realize any
prescribed sequence of $m$ signs of support differences. We take their product and adjoin
$\ell-1$ further copies of the pair by deformed products. We then take
a pyramid over the polar of the resulting polytope. Translates of this
pyramid shatter $\ell m$ points, one for each comparison. We enlarge the
set twice. First, we construct a larger polytope whose translates can
select subsets independently in $r$ copies of the shattered set, giving
$r\ell m$ shattered points. We then use this larger polytope as a common
base for $g$ pyramids. Moving an apex parallel to the base translates its
halfway section, so each apex can select a subset of its own copy of the
$r\ell m$ points. As the $g$ apices vary independently, the resulting convex hulls
shatter $gr\ell m$ points. Tables~\ref{tab:road-inter} and~\ref{tab:road-large} give the steps
for intermediate and large excess, respectively, and indicate where each
is proved.

The two regimes differ in the choice of the starting pair and in the
placement of the $g$ apices. For intermediate excess, we start with two
simplices and place the apices over the vertices of a $(g-1)$-simplex.
The product of the starting pair has only two more facets than its
dimension, and each additional apex adds one vertex and one dimension.
This keeps the vertex excess within the prescribed bound $k-d$.
For large excess in dimensions $d\ge64$, we start with a four-dimensional
pyramid and a polygon. Their product stays six-dimensional as the number
$m$ of comparisons grows. We place the apices over the vertices of a
second polygon, so their auxiliary positions lie in a plane even when
$g$ is of order $k$.

\begingroup
\setlength{\intextsep}{6pt plus 2pt minus 2pt}
\begin{roadtable}
  {Bounded excess ($1\le s<32$, $s\le d$).}
  {tab:road-bounded}
\renewcommand{\arraystretch}{1.00}
\begin{tabularx}{\linewidth}{@{}r Y P{.18\linewidth}@{}}
\toprule & Construction & Where proved \\
\midrule
1 & For a power of two $p\ge 2$, construct $m=(p/2)\log p$ rectangles
    in a $p\times p$ grid. For any prescribed subfamily, there is a
    permutation $\pi$ of $[p]$ whose graph $\{(i,\pi(i)):i\in[p]\}$
    meets precisely the rectangles in that subfamily.
  & Lemma~\ref{lem:rectangles} \\
2 & Represent each rectangle by a point in $\R^4$. Each grid point
    defines a halfspace that excludes precisely the points representing
    rectangles that contain it.
  & Lemma~\ref{lem:gap} \\
3 & Choose a permutation independently in each of $q$ coordinate
    blocks. For each $i\in[p]$, concatenate the normals from the marked
    grid points with first coordinate $i$, one from each block. The resulting $p$ halfspaces realize the prescribed
    labeling of all $qm$ points.
  & Lemma~\ref{lem:halfspaces} \\
4 & When $4q\le d$ and $p\le d$, embed the points in $\R^d$ and
    complete each halfspace intersection to a $d$-simplex with the
    same labeling.
  & Lemma~\ref{lem:simplexcompletion} \\
5 & Take $q=\lfloor d/4\rfloor$ and let $p$ be the largest power
    of two at most $d$. Then $qm$ is of order $d^2\log d$.
  & Proposition~\ref{prop:simplex} \\
6 & Since a $d$-simplex has $d+1$ vertices, the same shattered set
    gives the required lower bound throughout the bounded-excess range.
  & Corollary~\ref{cor:boundedexcess} \\
\bottomrule
\end{tabularx}
\end{roadtable}

\begin{roadtable}
  {Intermediate excess ($32\le s\le d$).}
  {tab:road-inter}
\renewcommand{\arraystretch}{1.02}
\begin{tabularx}{\linewidth}{@{}r Y P{.20\linewidth}@{}}
\toprule & Construction & Where proved \\
\midrule
1 & Take two simplices of dimension $2^m$. On each of $2^m$ parameter
    intervals, the first simplex realizes a different sequence of $m$
    signs. The difference of the two support values ranges over the
    same interval of values in every case.
  & Lemma~\ref{lem:pair} \\
2 & Start with the ordinary product of the first pair and adjoin the other $\ell-1$ pairs by deformed products. The interval selects the
    new sequence and the position within it selects the earlier ones.
    The resulting polytope $Q$ realizes $\ell m$ independent signs in
    dimension $D=\ell 2^{m+1}$ with at most $D+2\ell$ facets.
  & Lemma~\ref{lem:composition}, Corollary~\ref{cor:supportbudgets} \\
3 & Form a pyramid over the polar of $Q$. Its translates shatter
    $\ell m$ points using translation vectors in a fixed plane.
  & Lemma~\ref{lem:height} \\
4 & Embed the pyramid once and add an auxiliary triangle for each of
    $r$ copies of the point set. One translate of the enlarged polytope
    selects a subset independently in each copy.
  & Lemma~\ref{lem:replication} \\
5 & Use the enlarged polytope as a common base. Place $g$ moving
    apices over the vertices of a $(g-1)$-simplex. Each apex labels
    its own copy of the $r\ell m$ points.
  & Lemma~\ref{lem:sharedbase} \\
6 & The final vertex excess is at most $2\ell+2$. Take $\ell\asymp s$,
    $m\asymp\log(ed/s)$, and $r,g\asymp d$. Then
    $gr\ell m\asymp d^2s\log(ed/s)$.
  & Proposition~\ref{prop:accounting}, Section~\ref{sec:intermediate} \\
\bottomrule
\end{tabularx}
\end{roadtable}

\begin{roadtable}
  {Large excess ($k\ge2d$, $d\ge64$).}
  {tab:road-large}
\renewcommand{\arraystretch}{1.02}
\begin{tabularx}{\linewidth}{@{}r Y P{.20\linewidth}@{}}
\toprule & Construction & Where proved \\
\midrule
1 & Use a four-dimensional pyramid and a polygon to realize all
    sequences of $m$ signs on separate parameter intervals. Their Cartesian product is six-dimensional and has at most $F_m=(2m+3)2^m-2$ facets.
  & Lemma~\ref{lem:sixpair} \\
2 & Start with the ordinary product of the first pair and adjoin the other $\ell-1$ pairs by deformed products. One parameter selects all
    $\ell m$ signs independently on a polytope $Q$ of dimension $6\ell$ with
    at most $\ell F_m$ facets.
  & Lemma~\ref{lem:composition}, Corollary~\ref{cor:supportbudgets} \\
3 & Form a pyramid over the polar of $Q$. It has at most $\ell F_m+1$
    vertices, and its translates shatter $\ell m$ points.
  & Lemma~\ref{lem:height} \\
4 & Embed the pyramid once and add $r$ auxiliary triangles. Translates
    of the enlarged polytope shatter $r\ell m$ points using at most $3r$
    additional vertices.
  & Lemma~\ref{lem:replication} \\
5 & Use the enlarged polytope as a common base. Place $g$ moving
    apices over the vertices of a polygon so that each controls its own
    copy of the $r\ell m$ points.
  & Lemma~\ref{lem:sharedbase} \\
6 & Take $\ell,r\asymp d$, $g\asymp k$, and $m\asymp\log(ek/d)$.
    Successive pyramids bring the hull to dimension $d$ within the
    $k$-vertex bound, with $gr\ell m\asymp kd^2\log(ek/d)$ points.
  & Proposition~\ref{prop:accounting}, Section~\ref{sec:large} \\
\bottomrule
\end{tabularx}
\end{roadtable}

\endgroup
For $4\le d<64$ and $k\ge2d$ the target is of order $k\log k$ with
uniform constants. The grid rectangles give this bound in dimension
four, and $d-4$ successive pyramids carry the shattered set into
dimension $d$ at a cost of one vertex each (Proposition~\ref{prop:four}).

\subsection*{Organization of the paper}
Section~\ref{sec:upper} proves the upper bound.
Section~\ref{sec:rectangles} constructs the lower bounds for bounded
excess and bounded dimension.
Sections~\ref{sec:support} and~\ref{sec:conversion} develop the
support-function and amplification constructions, and
Section~\ref{sec:parameters} chooses their parameters to complete
the proof of the main theorem. Section~\ref{sec:workedexample} follows
two pairs of triangles through both enlargements to eight shattered points.
Section~\ref{sec:low} treats dimensions one through three.
Finally, Section~\ref{sec:fixed} strengthens the lower bounds by
fixing $\lfloor k/2\rfloor$ of the points defining the convex hull
and prescribing the heights of the remaining points.

\section{The upper bound}\label{sec:upper}
Kupavskii~\cite[Theorem~2]{Kupavskii} proved $V(d,k)\le 8d^2k\log k$
by counting determinant sign patterns for simplices spanned by the
vertices of a polytope. We use the same method to identify the facets
directly. Each candidate facet hyperplane is spanned by $d$ of the $k$
listed points in general position, giving at most $\binom{k}{d}$ candidates.

For full-dimensional witnesses, the order in Proposition~\ref{prop:upper}
also follows by retaining the
exact number $\binom{k}{d+1}$ of candidate simplices in Kupavskii's
sign-pattern estimate. On $n$ test points his count is
$2n(d+1)\binom{k}{d+1}=2n(k-d)\binom{k}{d}$, and the perturbation
below lets us take the listed points in general position.
For simplices, the refined bound improves
$O(d^3\log d)$ to $O(d^2\log d)$, and for $k=2d$ it improves
$O(d^3\log d)$ to $O(d^3)$.

\begin{proposition}\label{prop:upper}
For $d\ge1$ and $k\ge d+1$,
\[
 V(d,k)<2dk\log\!\left(16ed\binom{k}{d}\right).
\]
For $d\ge4$, one has $V(d,k)\le8dk\log\binom{k}{d}$.
\end{proposition}
\begin{proof}
Suppose $X$ is a shattered set of $n$ points. For each $Y\subseteq X$,
write a polytope realizing $Y$ as
\[
 P=\conv(v_1,\ldots,v_k),
\]
initially repeating vertices if necessary. Dilate $P$ slightly about an
interior point. This puts every point of $Y$ in the interior, and the
dilation can be chosen small enough that all points of $X\setminus Y$
remain outside. Now $X$ has positive distance from the boundary of the
dilated polytope. Moving each of the dilated points $v_i$ by less than
this distance preserves the strict realization, since the support value
in any unit direction changes by at most the largest vertex displacement.
We may therefore assume that every $d+1$ listed points are affinely
independent and that no hyperplane through $d$ of them meets $X$.
Indeed, each forbidden equality is the vanishing of a nonzero determinant
polynomial in the listed coordinates, and the union of these finitely
many zero sets has empty interior.

Put $a=dk$ and $B=\binom{k}{d}$. For each $I=\{i_1<\cdots<i_d\}
\subseteq[k]$, orient the hyperplane through those listed points by
\[
 D_I(y)=\det\bigl(v_{i_2}-v_{i_1},\ldots,v_{i_d}-v_{i_1},
                         y-v_{i_1}\bigr).
\]
Evaluate $D_I$ at the other $k-d$ listed points and at the $n$ points of
$X$. This hyperplane supports a facet exactly when the first $k-d$
signs agree. Their common sign determines the inward side.
A test point of $X$ satisfies the facet inequality precisely when its determinant has this same sign. Every facet
occurs this way in general position. A point of $X$ belongs to the hull
precisely when it lies on the inward side of every facet. Thus the labels on $X$ are
determined by $M=(n+k-d)B$ nonzero signs of polynomials of degree
at most $d$ in the $a$ coordinates of the listed points.

We may suppose $n\ge a$, since both bounds are immediate otherwise.
In particular $M\ge a$. Warren's theorem~\cite{Warren} bounds the
number of strict sign patterns by $(4edM/a)^a$. Since
$M\le 2nB$, realizing all $2^n$ labelings requires
\[
 2^x\le Ax,\qquad x=n/a,\quad A=8edB.
\]
For $A\ge2$ this implies $x<2\log(2A)$. Indeed, $2^x/x$ increases for
$x\ge2$ and at $x=2\log(2A)$ it equals $2A^2/\log(2A)>A$.
This proves the first estimate. For $d\ge4$ we have $k\le n/4$,
so $M\le5nB/4$ and the same calculation gives
$n<2dk\log(10edB)$. Since $B\ge d+1$ and
$10ed\le(d+1)^3$ for $d\ge4$, we obtain $n\le8dk\log B$.
\end{proof}

\section{From grid rectangles to shattering by polytopes}\label{sec:rectangles}
A family of rectangles in a square grid will give two lower bounds. For
bounded vertex excess it suffices to shatter a set of order $d^2\log d$
by $d$-simplices. For $k\ge2d$ in dimensions $4\le d<64$, we need
instead a bound of order $k\log k$ as the number of vertices grows.
We prove it first in dimension four and then take $d-4$ successive
pyramids.

In both constructions we represent a permutation $\pi$ of $[p]$ by marking the points $(i,\pi(i))$, $i\in[p]$, in the grid $[p]\times[p]$. These points form the graph of $\pi$, with exactly one mark in each row and each column. Lemma~\ref{lem:rectangles} gives a fixed family of rectangles such that, for any prescribed subfamily, we can choose $\pi$ so that its graph meets each rectangle in the subfamily exactly once and misses all the others. For the simplex bound, each rectangle gives a point and each marked
grid point gives a halfspace. The intersection of these halfspaces
contains the point for a rectangle exactly when the permutation misses
that rectangle. For the four-dimensional bound, we associate a different
point to each rectangle. The lifted marks and four fixed points on the
coordinate axes span a polytope containing the point for a rectangle
exactly when the permutation meets it. The example at the end of the
section follows one permutation through both constructions.

\subsection{Selecting rectangles by permutations}
The rectangle families go back to the coloring and $\varepsilon$-net
constructions of Pach and Tardos~\cite[Section~2]{PT10},
\cite[proof of Lemma~2.1]{PT13}. We use the binary-prefix
description of Kupavskii, Mustafa, and Pach~\cite[Section~4, proof
of Lemma~4]{KMP}, taking the internal levels with their parameter
$k=h+1$. The property that a selected point set meets each prescribed
rectangle exactly once and misses the others is explicit
in Csik\'os, Mustafa, and Kupavskii~\cite[Lemma~3 and the following
remark]{CMK}. Here the selected point set is the graph of a permutation.

\begin{lemma}\label{lem:rectangles}
For every integer $h\ge1$, put $p=2^h$ and $m=(p/2)\log p$. There are
$m$ fixed rectangles $R_1,\ldots,R_m$ such that for each
$\omega\in\bits^m$ one can choose a permutation $\pi_\omega$ of $[p]$
with
\[
 \#\{i\in[p]:(i,\pi_\omega(i))\in R_j\}=\omega_j\qquad(j\in[m]).
\]
\end{lemma}
\begin{proof}
Identify $[p]$ with the binary words of length $h$ in lexicographic
order. The indices beginning with a fixed prefix $\alpha$ are consecutive.
Let $I_\alpha$ be their interval, extended half a unit at each end.

We construct a permutation in $h$ stages. Each stage reads one bit from
the right end of the remaining input and appends one bit to the output.
Thus the state at the beginning of stage $\ell$ is
$(\alpha b,\beta)$, where $\alpha b$ is the unread input,
$|\alpha|=h-\ell$, $b\in\{0,1\}$, and the output $\beta$
already has length $\ell-1$.
For each pair $(\alpha,\beta)$ there are just two such states.
A \emph{switch} sends them to $(\alpha,\beta b')$.
Give this switch its own control bit. A control bit of one sets $b'=b$,
and a control bit of zero sets $b'=1-b$. Either choice maps the two
input states bijectively to the two output states. Since these pairs
partition all the states, each stage, and hence the entire map from
input words to output words, is a bijection.

Associate to this switch the rectangle $I_{\alpha1}\times I_{\beta1}$.
An input-output pair belongs to this rectangle precisely when the
transition at this switch is
$(\alpha1,\beta)\mapsto(\alpha,\beta1)$. Exactly one original input
reaches $(\alpha1,\beta)$, regardless of the earlier switches, and later
switches only append bits to the output. Thus the rectangle contains
one point of the graph if the control bit is one and none if it is zero. At
each stage there are $2^{h-\ell}2^{\ell-1}=p/2$ switches.
The length of the first prefix identifies the stage, and the two
prefixes identify the switch. This gives $h(p/2)=m$ distinct rectangles
whose control bits can be prescribed independently.
\end{proof}

\subsection{Encoding rectangles in dimension four}
We lift the grid to $\R^4$ and associate a linear form to each rectangle.
At the image of a grid point the form has four positive terms, one for
each defining inequality of the rectangle. Its value is less than $4$
exactly when the grid point lies in the rectangle. This is an explicit form of the lifting
and stretching argument of Pach and Tardos~\cite[proof of Theorem~2 and
Lemma~2.3]{PT13}. See also~\cite[Lemma~7]{KMP} and \cite[Section~3]{CMK}.

Map all $p^2$ grid points to $\R^4$ and, for each word $\omega$,
select the $p$ images on its permutation graph. Write
\[
 A(i,\ell)=(64^i,64^{-i},64^\ell,64^{-\ell}),\qquad
 A_{\omega,i}=A(i,\pi_\omega(i)).
\]
For the fixed rectangle
$R_j=[L_j-1/2,U_j+1/2]\times[K_j-1/2,V_j+1/2]$ define
\[
 z_j=(64^{-U_j-1/2},64^{L_j-1/2},64^{-V_j-1/2},64^{K_j-1/2}).
\]

\begin{lemma}\label{lem:gap}
If $\omega_j=1$, then $\min_i\ip{z_j}{A_{\omega,i}}\le1/2$.
If $\omega_j=0$, then this minimum is at least $8$.
\end{lemma}
\begin{proof}
At a grid point $(i,\ell)$ the four terms of $\ip{z_j}{A(i,\ell)}$ are
\[
 64^{i-U_j-1/2},\quad 64^{L_j-i-1/2},\quad
 64^{\ell-V_j-1/2},\quad 64^{K_j-\ell-1/2}.
\]
Inside the rectangle each exponent is at most $-1/2$, so the sum is
at most $4/8$. Outside, at least one exponent is at least $1/2$,
and its term alone is at least $8$. Applying these bounds to the $p$ points of the permutation graph
gives the claim.
\end{proof}

\subsection{Shattering by simplices}\label{sec:simplex}
Use the rectangle vectors $z_1,\ldots,z_m$ themselves as the test
points. For each marked point take the halfspace
$\ip{A_{\omega,i}}{z}\ge4$. Lemma~\ref{lem:gap} shows that their
intersection contains $z_j$ strictly when the permutation misses $R_j$
and excludes it when the permutation meets $R_j$. To realize a given
subset, choose a permutation meeting precisely the rectangles of the
points to be excluded.

In higher dimensions we put a copy of the rectangle vectors in each
of several disjoint $4$-dimensional coordinate blocks and choose a
permutation independently in each block. For each $i\in[p]$, take the marked grid point
with first coordinate $i$ in each block and concatenate their images
to form one normal.
A point in a given block sees only that block's four entries of the
normal. Thus the same $p$ inequalities suffice for all the blocks.

\begin{lemma}\label{lem:halfspaces}
For integers $q,h\ge1$ and $p=2^h$, intersections of $p$ halfspaces
in $\R^{4q}$ strictly shatter a fixed set of $qm=(q/2)p\log p$ points.
\end{lemma}
\begin{proof}
Let $Z_{\ell,j}$ have $z_j$ in its $\ell$th block and zeros in the
other blocks, for $\ell\in[q]$, $j\in[m]$. The points are distinct
because all coordinates of the $z_j$ are positive and the rectangles
have distinct endpoint lists. Given $Y\subseteq\{Z_{\ell,j}\}$,
choose in each block a permutation that misses $R_j$ exactly when
$Z_{\ell,j}\in Y$, and denote its word by $\omega_\ell$.
The required intersection consists of the $x\in\R^{4q}$ satisfying
\[
 \ip{V_i}{x}\ge4\quad(i\in[p]),\qquad
 V_i=(A_{\omega_1,i},\ldots,A_{\omega_q,i}).
\]
At $Z_{\ell,j}$ only one block contributes. Its value is
$\ip{A_{\omega_\ell,i}}{z_j}$, so precisely the chosen points satisfy
all the inequalities, and every inclusion and exclusion is strict.
\end{proof}

The intersection in Lemma~\ref{lem:halfspaces} may be unbounded.
If $p\le d$, we can realize the same subset by a simplex in $\R^d$.
The idea is to use the halfspace inequalities as affine coordinates,
then truncate the resulting orthant beyond the test points.

\begin{lemma}\label{lem:simplexcompletion}
Let $X\subset\R^d$ be finite. Every labeling of $X$ realized by an
intersection of at most $d$ halfspaces is realized strictly by a
$d$-simplex.
\end{lemma}
\begin{proof}
Write the original inequalities as $\ip{c_i}{x}\ge b_i$.
Decrease their thresholds slightly. All included points now satisfy
each inequality strictly, and each excluded point retains a strict
violation if the decrease is small enough. Perturb the normals
slightly to be linearly independent while preserving these strict
conditions on $X$. Extend them to a basis of $\R^d$ and choose the
threshold for each additional inequality small enough that all of
$X$ satisfies it strictly.

The affine coordinates $y_i=\ip{c_i}{x}-b_i$ now give an invertible
change of variables. In these coordinates the augmented intersection
is the nonnegative orthant. Choose $M>0$ larger than
$\sum_{i=1}^d y_i(x)$ at every $x\in X$. Cutting the orthant by
$\sum_i y_i\le M$ gives the simplex with vertices $0,Me_1,\ldots,Me_d$.
Every point of $X$ lies strictly below the new cutting hyperplane,
and its first $d$ inequalities retain the desired labeling. The inverse
affine image is the required $d$-simplex.
\end{proof}

The separate simplex result of Csik\'os, Mustafa, and
Kupavskii~\cite[Theorem~2]{CMK} concerns hyperplanes intersecting a
simplex. For point containment, the explicit construction of
Lemma~\ref{lem:halfspaces} gives the following constant.

\begin{proposition}\label{prop:simplex}
For every $d\ge4$, one has $V(d,d+1)\ge d^2\log d/56$.
\end{proposition}
\begin{proof}
Take $q=\lfloor d/4\rfloor$ coordinate blocks and let $p$ be the
largest power of two at most $d$. Embed the $qm$ points of
Lemma~\ref{lem:halfspaces} in $\R^d$ by appending zeros, and extend
the halfspace normals in the same way. There are at most $d$ inequalities
for each labeling, so Lemma~\ref{lem:simplexcompletion} gives a
realizing $d$-simplex. Since $q\ge1$ and $d\le4q+3\le7q$, we have
$q\ge d/7$, including $4\le d\le7$. Also $p\ge d/2$ and
$\log p\ge\log d-1\ge(\log d)/2$. Hence
\[
 |X|=\tfrac12qp\log p\ge d^2\log d/56 .
\]
\end{proof}

\begin{corollary}\label{cor:boundedexcess}
For $d\ge4$ and $1\le s<32$ with $s\le d$,
\[
 V(d,d+s)\ge d^2s\log(ed/s)/3472 .
\]
\end{corollary}
\begin{proof}
A $d$-simplex has $d+1\le d+s$ vertices, so the same fixed set
works for every $s$ in this range. Since $s\le31$ and $d\ge4$,
$s\log(ed/s)\le31\log(ed)\le62\log d$.
Apply Proposition~\ref{prop:simplex}.
\end{proof}

\subsection{Shattering by four-dimensional polytopes}
We now take the convex hull of the marked grid-point images together
with four fixed points on the coordinate axes. For each rectangle $R_j$
we need a test point that this hull contains when $R_j$ is met.
If $R_j$ is missed, every marked image satisfies $\ip{z_j}{x}\ge8$.
Take $P_j$ to be the coordinatewise reciprocal of $z_j$, so that
$\ip{z_j}{P_j}=4$. These test points are distinct because their
coordinates determine the rectangle endpoints. The four axis points
can be chosen once for all rectangles and permutations.

\begin{lemma}\label{lem:cap}
For any integer $A\ge p+1$, put $R=64^A$. The four-polytope
\[
 C_\omega=\conv\bigl(\{A_{\omega,i}:i\in[p]\}\cup
                        \{Re_1,Re_2,Re_3,Re_4\}\bigr)
\]
has at most $p+4$ vertices, contains $P_j$ in its interior if $\omega_j=1$, and excludes $P_j$ if $\omega_j=0$.
\end{lemma}

\begin{proof}
The points $Re_1,\ldots,Re_4$ span the tetrahedron
$\{y\ge0:\sum_\ell y_\ell=R\}$. Every selected image lies strictly
below its hyperplane, since its coordinate sum is at most
$2\cdot64^p+2/64<R$. Hence $C_\omega$ has dimension four. Each
coordinate of $P_j$ is at most $64^{p+1/2}\le R/8$, so $P_j$
also lies strictly below the hyperplane.

If $R_j$ is met, take the image $a$ of a selected grid point in $R_j$.
By Lemma~\ref{lem:gap}, each coordinate product $a_\ell(z_j)_\ell$
is at most $1/8$. Thus $a_\ell\le(P_j)_\ell/8$ for every $\ell$.
Every coordinate increases along the ray from $a$ through $P_j$,
so the ray meets the relative interior of the tetrahedron beyond $P_j$.
Hence $P_j$ lies in the interior of the four-simplex spanned by $a$
and the tetrahedron, and therefore in the interior of $C_\omega$.

If $R_j$ is missed, every selected image $a$ satisfies
$\ip{z_j}{a}\ge8$ by Lemma~\ref{lem:gap}. Each fixed vertex also
satisfies $\ip{z_j}{Re_\ell}=R/(P_j)_\ell\ge8$. Thus
$\ip{z_j}{x}\ge8$ for every $x\in C_\omega$, whereas
$\ip{z_j}{P_j}=4$. Hence $P_j\notin C_\omega$.
\end{proof}

Taking successive pyramids gives, for every integer $a\ge0$ and $k\ge d+1$,
\begin{equation}\label{eq:padding}
 V(d+a,k+a)\ge V(d,k).
\end{equation}
Indeed, we embed the original point set in the base hyperplane, where
the pyramid agrees with its base. Each new apex can be fixed independently
of the labeling.

\begin{proposition}\label{prop:four}
For $d\ge4$ and $k\ge2d$, one has $V(d,k)\ge k\log k/64$.
In dimension four this holds for every $k\ge5$.
\end{proposition}
\begin{proof}
For $k\ge16$, set $A=\lceil k/2\rceil$, $R=64^A$, and let $p$ be
the largest power of two at most $A-1$. In dimension four,
Lemma~\ref{lem:cap} shatters $(p/2)\log p$ points. In dimension
$d>4$, take $d-4$ successive pyramids with fixed apices
$Re_5,\ldots,Re_d$. By~\eqref{eq:padding}, the same points are shattered.
The resulting polytope has at most $p+d$ vertices. For $d\le k/2$ this is
at most $k$, since $p\le\lceil k/2\rceil-1$.

Now $p>(A-1)/2\ge k/8$, so
$\log p\ge\log k-3\ge(\log k)/4$ for $k\ge16$.
Thus $(p/2)\log p\ge k\log k/64$. In the remaining cases
$k<16$ the claimed lower bound is less than one, and translates of
a full-dimensional simplex shatter a single point.
\end{proof}

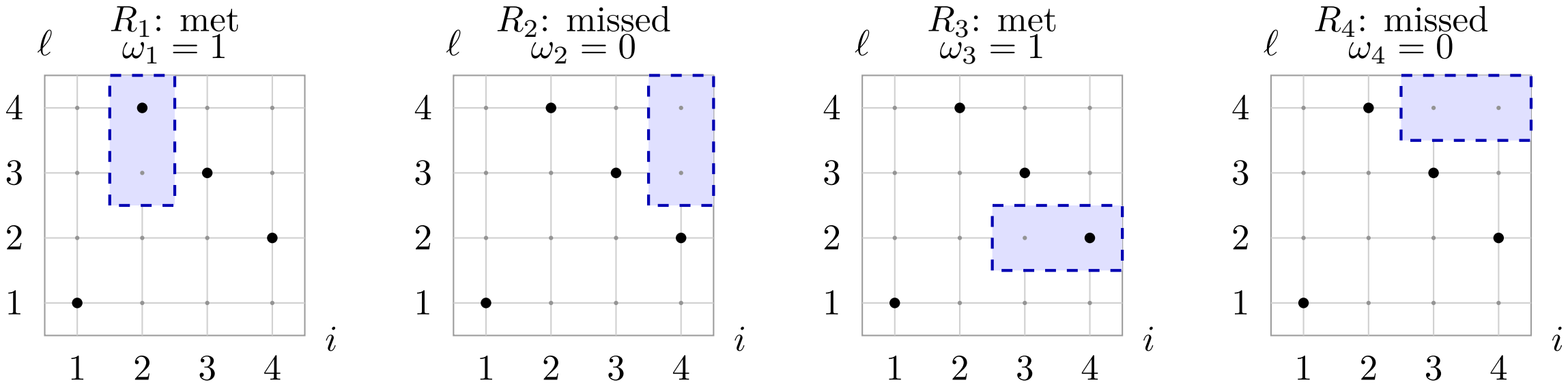
\begin{figure}[H]
\centering
\begingroup
\newcommand{\GridRectanglePanel}[7]{%
\begin{minipage}[t]{.245\linewidth}\centering
\begin{tikzpicture}[x=.63cm,y=.63cm,font=\footnotesize]
  \path[use as bounding box] (-.20,-.25) rectangle (5.05,5.80);
  \draw[black!38,thin] (.5,.5) rectangle (4.5,4.5);
  \foreach \i in {1,...,4}{
    \draw[black!18,thin] (\i,.5)--(\i,4.5);
    \draw[black!18,thin] (.5,\i)--(4.5,\i);
    \node[below] at (\i,.40) {$\i$};
    \node[left] at (.40,\i) {$\i$};
  }
  \path[fill=blue!12,draw=blue!70!black,thick,dashed]
    (#2,#3) rectangle (#4,#5);
  \foreach \i in {1,...,4}{\foreach \j in {1,...,4}{
    \fill[black!42] (\i,\j) circle[radius=.033];
  }}
  \foreach \i/\j in {1/1,2/4,3/3,4/2}{
    \fill[black] (\i,\j) circle[radius=.081];
  }
  \node at (2.5,5.33) {$R_{#1}$: #6};
  \node at (2.5,4.90) {$\omega_{#1}=#7$};
  \node[right] at (4.58,.45) {$i$};
  \node[above] at (.50,4.58) {$\ell$};
\end{tikzpicture}
\end{minipage}%
}
\GridRectanglePanel{1}{1.5}{2.5}{2.5}{4.5}{met}{1}\hfill
\GridRectanglePanel{2}{3.5}{2.5}{4.5}{4.5}{missed}{0}\hfill
\GridRectanglePanel{3}{2.5}{1.5}{4.5}{2.5}{met}{1}\hfill
\GridRectanglePanel{4}{2.5}{3.5}{4.5}{4.5}{missed}{0}
\endgroup
\caption{The permutation with one-line notation $(1,4,3,2)$ on the $4\times4$ grid, shown
against each of the four fixed rectangles. Its graph meets $R_1$ at
$(2,4)$ and $R_3$ at $(4,2)$, realizing the word $(1,0,1,0)$.
The rectangle boundaries lie at half-integers.}
\label{fig:grid_rectangles}
\end{figure}

\begin{example}[A permutation on the $4\times4$ grid]
Take $p=4$, so there are four rectangles and sixteen possible words.
Figure~\ref{fig:grid_rectangles} shows the permutation $(1,4,3,2)$,
whose graph meets $R_1$ and $R_3$, giving $\omega=(1,0,1,0)$.
For instance, $R_1=I_{01}\times I_1$ comes from the first-stage switch
with $\alpha=0$ and empty $\beta$. The input $01$ goes to $11$, giving
the marked point $(2,4)$ in $R_1$.

The grid points in $R_1$ have $i=2$ and $\ell\in\{3,4\}$.
At $(2,4)$ the four terms of $\ip{z_1}{A(2,4)}$ are
$1/8,1/8,1/8,1/512$. Their sum is less than $4$, so the halfspace
with normal $A(2,4)$ excludes $z_1$. The grid points in $R_2$
have $i=4$ and $\ell\in\{3,4\}$. The only mark with $i=4$ is $(4,2)$,
so $\ip{z_2}{A_{\omega,i}}\ge8$ for every $i$.
The intersection of the four halfspaces contains precisely $z_2,z_4$
among the rectangle points. Lemma~\ref{lem:simplexcompletion} gives
a four-simplex selecting the same two points.

For the convex hull of Lemma~\ref{lem:cap}, use $R=64^5$ and the
reciprocal points $P_j$. Each of the four terms at $(2,4)$ is at most
$1/8$, so $A(2,4)$ is coordinatewise at most $P_1/8$. The hull
contains $P_1,P_3$ in its interior and excludes $P_2,P_4$.
\end{example}

\FloatBarrier
\section{Realizing all sign patterns with one parameter
}\label{sec:support}

For a nonempty compact convex set $Q\subset\R^D$, write
$h_Q(w)=\max_{x\in Q}\ip wx$. We seek a single polytope $Q$ and fixed
perturbations $a_1,\ldots,a_p$ such that we can choose, for each $j$,
whether adding $a_j$ raises or lowers the support value. More precisely,
we say that $Q$ realizes \emph{$p$ independent support differences along a line}
if there are such fixed perturbations and an affine line $w=w_0+\tau u$,
with $u\ne0$, on which the differences
\begin{equation}\label{eq:supportproperty}
 h_Q(w+a_j)-h_Q(w),\qquad j\in[p],
\end{equation}
realize all strict sign patterns in $\{-1,1\}^p$. A single value of
$\tau$ must give all the signs in a prescribed pattern.
Section~\ref{sec:translation_conversion} will turn these $p$ comparisons
into membership tests for $p$ fixed points. Each facet of $Q$ will
supply a vertex of the polar, so we also count the facets.

Write $p=\ell m$ and group the signs into $\ell$ successive words of
length $m$. We first construct two polytopes $B_1,B_2$ for one word.
Each of the $2^m$ words has its own parameter interval. Throughout that
interval $B_1$ gives the prescribed $m$ signs. The difference between
the unperturbed supports of $B_1$ and $B_2$ takes the same range of
values in every interval. Once the interval fixes the newest word,
we will use this difference to select the earlier words on a deformed
product.

\subsection{One interval for each word}\label{sec:supportpairs}

Fix $m\ge1$ and list the $n=2^m$ words in $\{-1,1\}^m$ as rows $(\sigma_{a,1},\ldots,\sigma_{a,m})$ in
any fixed order. Assign row $a$ the interval $I_a=(a-1/8,a+1/8)$
and put $e_{a,j}=\sigma_{a,j}/8$. Both constructions use a pair of
polytopes $B_1,B_2$, each with the origin in its interior, and affine
lines of directions $w_1(t),w_2(t)$ traced with the same parameter.
A fixed perturbation $q_j$ on $B_1$ must read column $j$
throughout the interval for row $a$, so we require
\begin{equation}\label{eq:increment}
 h_{B_1}(w_1(t)+q_j)-h_{B_1}(w_1(t))=e_{a,j}
 \qquad (t\in I_a,\ 1\le j\le m).
\end{equation}
The second polytope allows us to use the freedom left in $t$ once
the word is fixed. On the same interval the residual must satisfy
\begin{equation}\label{eq:residual}
 D(t):=h_{B_1}(w_1(t))-h_{B_2}(w_2(t))
       =-\varepsilon(t-a),\qquad \varepsilon=1/4.
\end{equation}
On every $I_a$, the range of $D$ is $(-1/32,1/32)$. We can
therefore prescribe a residual value independently of the word.

The two support functions will be upper envelopes of affine functions.
Set $C=10n^2$ and, for $i\in[n]$, let
\[
 f_i(t)=C-i^2+2it=C+t^2-(i-t)^2,\qquad
 g_i(t)=f_i(t)+\varepsilon(t-i).
\]
The graph of $f_i$ is tangent to $C+t^2$ at $i$. Its vertical distance
below the parabola is $(i-t)^2$, so the largest tangent value comes
from the integer $i$ closest to $t$. Since $g_i(t)=f_i(t-\varepsilon/2)
+\varepsilon t$, the maximizing index for $g_i$ is closest to
$t-\varepsilon/2$.
Throughout $I_a$ both indices are $a$, giving exactly the difference
$f_a(t)-g_a(t)=-\varepsilon(t-a)$. We also need the first maximizer
to survive the perturbation for any column. Writing $t=a+u$, we have,
for $i\ne a$,
\begin{align*}
 f_a(t)-f_i(t)&=(a-i)^2+2u(a-i)>3/4,\\
 g_a(t)-g_i(t)&=(a-i)^2+(2u-\varepsilon)(a-i)>1/2.
\end{align*}
Indeed, $|u|<1/8$ and $|a-i|\ge1$. Perturbing each competing
value by at most $1/8$ reduces the first gap by at most $1/4$.

\begin{lemma}[Two simplices]\label{lem:pair}
For every $m\ge1$, two $n$-simplices realize
\eqref{eq:increment}--\eqref{eq:residual}, where $n=2^m$.
Their Cartesian product has dimension $a_m=2n$ and $a_m+2$ facets.
\end{lemma}
\begin{proof}
Use a separate copy of $\conv(e_1,\ldots,e_n,-\mathbf1)\subset\R^n$
for each polytope, where $e_i$ denotes the $i$th standard basis vector.
The $n+1$ vertices are affinely independent and their sum is zero.
Each coordinate corresponds to one row. Give $w_1(t)$ coordinates
$f_i(t)$, give $w_2(t)$ coordinates $g_i(t)$, and take for $q_j$ the
column $(e_{i,j})_{i\in[n]}$. Each entry of each direction, including
$w_1(t)+q_j$, is positive on the row intervals by the choice of $C$.
Hence its value at $-\mathbf1$ is negative and its support is its
largest coordinate. In $I_a$ the three directions $w_1(t)$,
$w_1(t)+q_j$, and $w_2(t)$ consequently have support values
$f_a(t)$, $f_a(t)+e_{a,j}$, and $g_a(t)$, respectively.
Their differences are exactly the two required values.
\end{proof}

The product of the two simplices has only two more facets than its
dimension, but the dimension grows as $2^{m+1}$. For large vertex
excess we use a different pair whose product has dimension six for
every $m$. We place the sign table on a lifted grid. Here the row is
selected by $t$, and the column in that row by the perturbation.

\begin{lemma}[A four-dimensional pyramid and a polygon]\label{lem:sixpair}
For every $m\ge1$, a four-dimensional pyramid $B_1$ and a
two-dimensional polygon $B_2$ realize
\eqref{eq:increment}--\eqref{eq:residual}. 
Their Cartesian product has dimension $6$ and at most $F_m=(2m+3)2^m-2$ facets.
\end{lemma}
\begin{proof}
Add a column $0$, with $e_{i,0}=0$, for the unperturbed direction.
For $i\in[n]$ and $0\le h\le m$, put
\[
 v_{i,h}=(2i,2h,-1,C-i^2-h^2+e_{i,h}).
\]
Take $w_1(t)=(t,0,0,1)$ and $q_j=(0,j,j^2,0)$ for $0\le j\le m$.
The constant third coordinate contributes the $-j^2$ needed to
complete the square, giving
\[
 \ip{w_1(t)+q_j}{v_{i,h}}=f_i(t)-(h-j)^2+e_{i,h}.
\]
For $t\in I_a$, choosing a row other than $a$ loses more than $3/4$
in $f_i(t)$, and choosing a column other than $j$ loses at least one
in the squared term. The table entries differ by at most $1/4$.
Thus the unique maximizer is $v_{a,j}$, with value $f_a(t)+e_{a,j}$.
In particular, the unperturbed maximum is $f_a(t)$.

For the second polytope, write $g_i(t)=\alpha_i t+\beta_i$ and take
$p_i=(\alpha_i,\beta_i)$ and $w_2(t)=(t,1)$. Then
$\ip{w_2(t)}{p_i}=g_i(t)$, so the maximum over these points on $I_a$
is $g_a(t)$.

To form $B_1$ and $B_2$, take the convex hulls of the two lists
$(v_{i,h})$ and $(p_i)$, respectively, in each case adjoining the
negative of the mean of the list. The origin lies in the relative
interior of each hull, since it is a convex combination of all its
listed points with positive coefficients. By the choice $C=10n^2$,
all the values on the original lists are positive in the directions
considered above. The added points therefore have negative values
and preserve the maxima. The support increment on $B_1$ is
$e_{a,j}$, and the difference between the unperturbed supports of
$B_1$ and $B_2$ is $f_a(t)-g_a(t)=-\varepsilon(t-a)$, as required.

To see that the grid spans the hyperplane $x_3=-1$, take columns
$0,1$ in two rows with opposite first signs. The four points project
to the corners of a rectangle in the first two coordinates. The
height change from column $0$ to column $1$ in row $i$ is
$-1+e_{i,1}$, so it differs between the two rows. Hence the four
points are not coplanar. The added point has third coordinate $1$,
so $B_1$ is a four-dimensional pyramid. For $B_2$, the points
$p_1,p_2$ have positive coordinates, with $\alpha_1<\alpha_2$ and
$\beta_1>\beta_2$. Thus they are linearly independent, and since
$0\in B_2$, the polygon has dimension two.

The base of $B_1$ has at most $N=n(m+1)$ vertices and hence at most
$2N-4$ facets by Euler's formula. The pyramid has one more facet
than its base, and $B_2$ has at most $n+1$ sides. Their product
therefore has at most $(2N-3)+(n+1)=(2m+3)2^m-2$ facets.
\end{proof}

\FloatBarrier
\subsection{Adding one word by a deformed product}\label{sec:composition}

Suppose $Q_A$ already realizes the earlier sign patterns along
$b_A+\tau u_A$. We want to add a word of $m$ signs and still use only
one parameter. An ordinary product would let the two factors use separate
parameters. Keeping all comparisons on one affine line ensures that the
translations in Lemma~\ref{lem:height} lie in a plane, however many
words have been added. Lemma~\ref{lem:replication} can then replicate
the whole point set at a cost of three additional vertices per copy.

Take a new pair $B_1,B_2$ from Section~\ref{sec:supportpairs}.
Choosing the interval $I_a$ fixes the new word. Within each $I_a$ the
support difference $D(t)$ runs through $(-1/32,1/32)$. We can therefore
choose one parameter for each earlier pattern and a single $T>0$
so that $TD(t)$ attains all these values on every $I_a$. We construct a deformed product in which
the direction on $Q_A$ is $b_A+TD(t)u_A$.
Section~\ref{sec:workedexample} carries this construction out for two
pairs of triangles.

\begin{lemma}[Composition of support comparisons]\label{lem:composition}
Let a $D_A$-polytope $Q_A$ with $0\in\interior Q_A$ and at most $F_A$
facets realize $p_A$ independent support differences along a line.
Let $B_1,B_2$ be full-dimensional polytopes with the origin in their
respective interiors. Suppose affine lines $w_1(t),w_2(t)$ and fixed
perturbations $q_1,\ldots,q_m$ satisfy~\eqref{eq:increment}--\eqref{eq:residual}
on the intervals $I_a$. Let $D_B=\dim B_1+\dim B_2$ and let
$F_B$ bound the sum of their facet counts. There is a $(D_A+D_B)$-polytope
$Q$ with $0\in\interior Q$ and at most $F_A+F_B$ facets that realizes
$p_A+m$ independent
support differences along one line.
\end{lemma}
\begin{proof}
Choose one parameter $\tau_S$ for each earlier pattern $S$, and take
$T>0$ large enough that $|\tau_S|/(T\varepsilon)<1/8$ for every $S$.
By~\eqref{eq:residual}, for each new row $a$ the choice
\begin{equation}\label{eq:twoparameters}
 t_{S,a}=a-\frac{\tau_S}{T\varepsilon}\in I_a
 \qquad\text{gives}\qquad TD(t_{S,a})=\tau_S.
\end{equation}

To make $D(t)$ enter the direction on $Q_A$, we scale $B_1$ and $B_2$
in opposite ways over each $x\in Q_A$. Put
$\lambda(x)=\delta T\ip{u_A}x$, with $\delta>0$ small enough that
$|\lambda(x)|\le1/2$ on $Q_A$, and take
\begin{equation}\label{eq:deformed_polytope}
 Q=\{(x,y_1,y_2):x\in Q_A,\quad
      y_1\in(1+\lambda(x))B_1,\quad y_2\in(1-\lambda(x))B_2\}.
\end{equation}
Both scales lie in $[1/2,3/2]$, so $Q$ is bounded. Since the
origin is interior to each $B_i$, we may write its facet inequalities
as $\ip cy\le1$. Each gives one inequality on $Q$, either
$\ip c{y_1}\le1+\lambda(x)$ or $\ip c{y_2}\le1-\lambda(x)$.
Together with those of $Q_A$, these are at most $F_A+F_B$ linear
inequalities, all strict at the origin. Thus $0\in\interior Q$ and
$\dim Q=D_A+D_B$.

Write $H_i=h_{B_i}(v_i)$. On the section over $x$, the maximum in
direction $(\delta\xi,v_1,v_2)$ is
\[
 \delta\ip{\xi}x+(1+\lambda(x))H_1+(1-\lambda(x))H_2
 =H_1+H_2+\delta\ip{\xi+T(H_1-H_2)u_A}x .
\]
Maximizing over $x\in Q_A$ gives
\begin{equation}\label{eq:deformedproduct}
 h_Q(\delta\xi,v_1,v_2)
 =H_1+H_2+\delta h_{Q_A}\bigl(\xi+T(H_1-H_2)u_A\bigr).
\end{equation}

Take the affine line $W(t)=(\delta b_A,w_1(t),w_2(t))$. Its direction
is nonzero since $D(t)$ varies on $I_a$. At $t=t_{S,a}$ we have
$T(H_1-H_2)=TD(t_{S,a})=\tau_S$. For an old perturbation $c$, adding
$(\delta c,0,0)$ leaves both $H_i$ fixed. By~\eqref{eq:deformedproduct}
the support increment is
\[
 \delta\big[h_{Q_A}(b_A+\tau_Su_A+c)-h_{Q_A}(b_A+\tau_Su_A)\big],
\]
which has the sign prescribed by $S$.

For a new column $j$, adding $(0,q_j,0)$ can change which section attains
the maximum. On each section over $x$, however, the maximum changes by
$(1+\lambda(x))e_{a,j}$, by~\eqref{eq:increment}. If $e_{a,j}>0$, the
section attaining the old maximum gains at least $e_{a,j}/2$.
If $e_{a,j}<0$, every section loses at least $|e_{a,j}|/2$.
Thus the global increment has the sign of $e_{a,j}$. The same
$t_{S,a}$ gives the earlier pattern $S$ and the word in row $a$, and
the line and perturbations are fixed for all choices of $S$ and $a$.
\end{proof}

\begin{corollary}\label{cor:supportbudgets}
For all positive integers $\ell,m$, there is a full-dimensional polytope
$Q$ containing zero in its interior that realizes $\ell m$ independent
support differences along one affine line. Its dimension and facet counts
can be chosen as follows, with $a_m=2^{m+1}$ and $F_m=(2m+3)2^m-2$.
\[
 \begin{array}{lcc}
 &\text{dimension}&\text{number of facets, at most}\\ \hline
 \text{two simplices per pair}&\ell a_m&\ell a_m+2\ell\\
 \text{a pyramid and a polygon per pair}&6\ell&\ell F_m
 \end{array}
\]
\end{corollary}
\begin{proof}
For the first word take the ordinary product $B_1\times B_2$ on the
line $(w_1(t),w_2(t))$. The supports of its factors add, so $(q_j,0)$
gives increment $e_{a,j}$ at $t=a$. Now apply
Lemma~\ref{lem:composition} once for each of the remaining $\ell-1$
words, using the entire polytope obtained so far as $Q_A$. Each step adds $m$ signs and
increases the dimension by $\dim B_1+\dim B_2$. The facet bounds also
add, so Lemmas~\ref{lem:pair} and~\ref{lem:sixpair} give the two rows.
\end{proof}

\begin{unnumberedremark}[Relation to deformed products]
The polytope in~\eqref{eq:deformed_polytope} is the convex hull of its
sections over the vertices of $Q_A$. Indeed, for fixed $b_i\in B_i$ the
map $x\mapsto(x,(1+\lambda(x))b_1,(1-\lambda(x))b_2)$ is affine.
Each section is the Minkowski interpolation between
$\tfrac12B_1\times\tfrac32B_2$ and $\tfrac32B_1\times\tfrac12B_2$,
with weight $1/2+\lambda(x)$ on the latter. These products have the
same normal fan, so this is a deformed product in the sense of Amenta
and Ziegler~\cite[Theorem~3.4]{AZ}. For the rank-one matrix description see
Section~2.4 and Proposition~2.12 of the author version of Sanyal and
Ziegler~\cite{SZ}. Ziegler~\cite{ZieglerPPP} uses deformed products
to study projections of products of polygons.
\end{unnumberedremark}

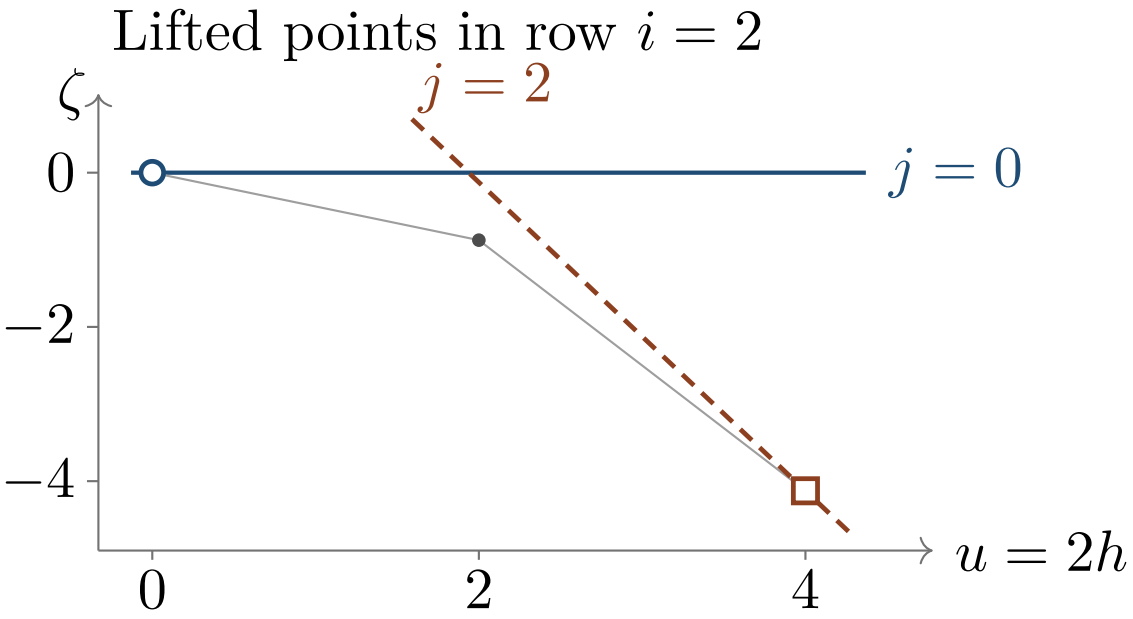
\begin{figure}[H]
\centering
\begingroup
\definecolor{gridbase}{RGB}{30,76,117}
\definecolor{gridtest}{RGB}{141,64,32}
\begin{tikzpicture}[font=\small,x=1cm,y=1cm]
  \begin{scope}[x=.86cm,y=.62cm]
    \node[anchor=west] at (-.48,4.75) {Table entries $8e_{i,h}$};
    \path[fill=black!6] (-.48,1.59) rectangle (4.75,2.41);
    \draw[black!55] (-.48,3.52)--(4.75,3.52);
    \draw[black!30] (1.9,-.44)--(1.9,4.25);
    \node at (0,4) {$i$};
    \node at (1,4) {word};
    \node at (2.42,4) {$h=0$};
    \node at (3.36,4) {$1$};
    \node at (4.30,4) {$2$};
    \foreach \i/\r/\w/\a/\b in
      {1/3/{++}/1/1,2/2/{+-}/1/-1,3/1/{-+}/-1/1,4/0/{--}/-1/-1}{
      \node at (0,\r) {$\i$};
      \node at (1,\r) {$\mathtt{\w}$};
      \node at (2.42,\r) {$0$};
      \node at (3.36,\r) {$\a$};
      \node at (4.30,\r) {$\b$};
    }
    \draw[gridbase,line width=.9pt]
      (2.42,2) circle[radius=.208cm];
    \draw[gridtest,line width=.9pt]
      (4.0,1.65) rectangle (4.60,2.35);
  \end{scope}
  \begin{scope}[shift={(5.54cm,2.04cm)},x=1.08cm,y=.51cm]
    \node[anchor=west] at (-.38,1.78) {Lifted points in row $i=2$};
    \draw[->,black!55] (-.33,-4.9)--(4.78,-4.9)
      node[right,text=black] {$u=2h$};
    \draw[->,black!55] (-.33,-4.9)--(-.33,1.02)
      node[left,text=black,inner sep=2pt] {$\zeta$};
    \foreach \u in {0,2,4}{
      \draw[black!55] (\u,-4.90)--(\u,-5.02)
        node[below,inner sep=2pt,text=black] {$\u$};
    }
    \foreach \z in {0,-2,-4}{
      \draw[black!55] (-.33,\z)--(-.40,\z)
        node[left,inner sep=2pt,text=black] {$\z$};
    }
    \draw[gridbase,line width=.8pt] (-.13,0)--(4.37,0)
      node[right,text=gridbase] {$j=0$};
    \draw[black!38] (0,0)--(2,-.875)--(4,-4.125);
    \draw[gridtest,densely dashed,line width=.9pt]
      (1.59,.695)--(4.27,-4.665);
    \node[above right,text=gridtest,inner sep=1pt] at (1.59,.695) {$j=2$};
    \filldraw[draw=gridbase,fill=white,line width=.9pt] (0,0) circle[radius=.075cm];
    \fill[black!70] (2,-.875) circle[radius=.045cm];
    \node[draw=gridtest,fill=white,line width=.9pt,
      minimum size=.16cm,inner sep=0pt] at (4,-4.125) {};
  \end{scope}
\end{tikzpicture}
\endgroup
\caption{Reading the second sign of $(+,-)$ at $t=2$. In row $2$, subtracting $C-4$ from the heights gives $\zeta=-h^2+e_{2,h}$ at $u=2h$. The maximum of $\zeta$ is zero in column $0$. The maximum of $\zeta+2u$ is $4-1/8$ in column $2$. The constant third coordinate contributes $-4$, giving the increment $-1/8$.}
\label{fig:lifted_grid}
\end{figure}

\begin{example}[One word of length two]
Take $m=2$. List the rows in the order $(+,+)$, $(+,-)$, $(-,+)$, $(-,-)$.
In the simplex construction of Lemma~\ref{lem:pair}, the two columns give
$q_1=(1,1,-1,-1)/8$ and $q_2=(1,-1,1,-1)/8$. Throughout $I_2$
the unperturbed direction and both perturbed directions are maximized at
$e_2$. The support increments are the second coordinates of $q_1$ and
$q_2$, namely $1/8$ and $-1/8$.

Figure~\ref{fig:lifted_grid} shows how the pyramid in
Lemma~\ref{lem:sixpair} gives the same second sign. At $t=2$,
the unperturbed direction attains its maximum at $v_{2,0}$. Here the
perturbation for column two is $q_2=(0,2,4,0)$. It changes the
maximizing vertex to $v_{2,2}$ and lowers the
support by $1/8$. For both pairs, $D(t)=-(t-2)/4$ varies throughout
$I_2$ while the word $(+,-)$ stays fixed.
\end{example}

\begin{figure}[H]
\centering
\begingroup
\newcommand{\DeformedSectionPanel}[5]{%
\begin{minipage}[t]{.325\linewidth}\centering
\begin{tikzpicture}[x=.95cm,y=.95cm,font=\small]
  \path[use as bounding box] (-2.35,-2.40) rectangle (2.35,2.55);
  \path[fill=blue!10,draw=blue!65!black,thick]
    (-#2,-#3) rectangle (#2,#3);
  \draw[->,black!65] (-1.68,0)--(1.92,0) node[right,text=black] {$y$};
  \draw[->,black!65] (0,-1.65)--(0,2.00);
  \node[right] at (0,1.80) {$z$};
  \foreach \t in {-1,1}{
    \draw[black!55] (\t,-.055)--(\t,.055);
    \draw[black!55] (-.055,\t)--(.055,\t);
  }
  \node[below left,inner sep=1pt] at (0,0) {$0$};
  \draw[<->] (-#2,-1.91)--(#2,-1.91)
    node[midway,below] {$#4$};
  \draw[<->] (-1.88,-#3)--(-1.88,#3)
    node[midway,left,inner sep=2pt] {$#5$};
  \node at (0,2.40) {$x=#1$};
\end{tikzpicture}
\end{minipage}%
}
\DeformedSectionPanel{-1}{.5}{1.5}{1}{3}\hfill
\DeformedSectionPanel{0}{1}{1}{2}{2}\hfill
\DeformedSectionPanel{1}{1.5}{.5}{3}{1}
\endgroup
\caption{Sections of the deformed product of three intervals at $x=-1,0,1$.
As $x$ increases, the first interval grows and the second shrinks.}
\label{fig:deformed_sections}
\end{figure}
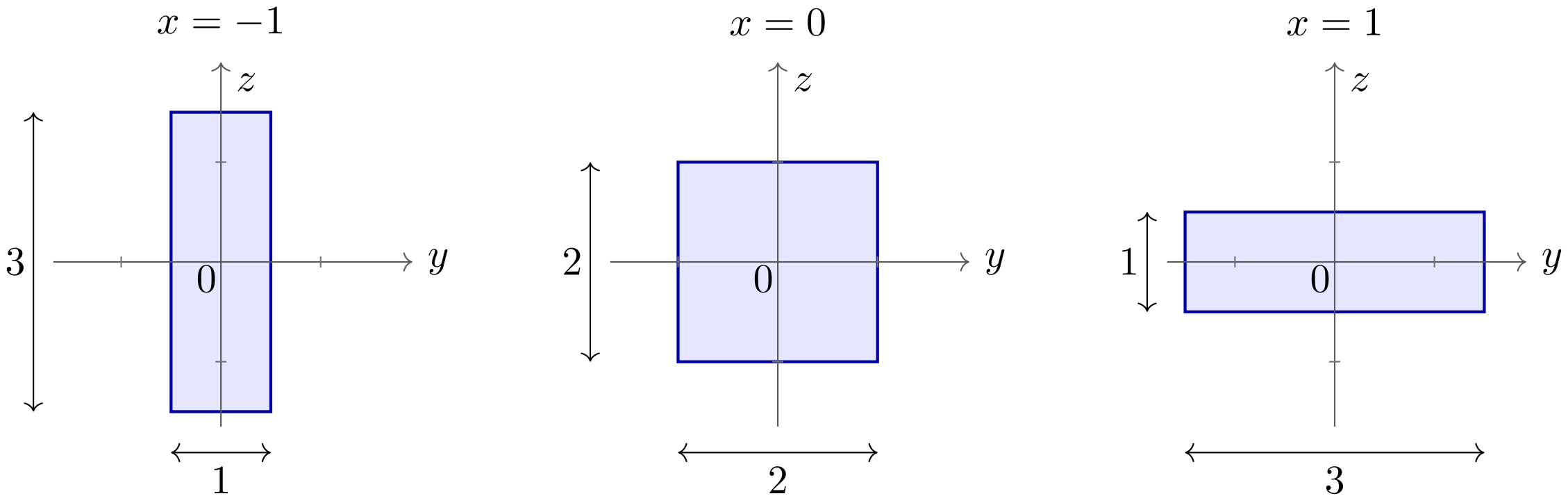

\begin{example}[Sections of a deformed product of intervals]
In~\eqref{eq:deformed_polytope} take $Q_A=B_1=B_2=[-1,1]$ and
$\lambda(x)=x/2$. The section over $x$ is a rectangle with side
lengths $2+x$ and $2-x$ (Figure~\ref{fig:deformed_sections}).
Its support in direction $(\beta,\gamma)$ is
$(1+x/2)|\beta|+(1-x/2)|\gamma|$. Thus the coefficient of $x$ is
$(|\beta|-|\gamma|)/2$, the difference of the two interval supports
divided by two.
\end{example}

\FloatBarrier
\section{From support comparisons to shattered point sets}\label{sec:amplification}\label{sec:conversion}
Corollary~\ref{cor:supportbudgets} provides a fixed polytope $Q$ and
$p=\ell m$ fixed perturbations. Given any subset of the perturbations,
we can choose one direction on a line so that precisely those perturbations
lower the support value. We will associate a point to each perturbation
and a translate of a fixed polytope to each choice of direction.
The translates will then shatter the $p$ points. We first enlarge this set
by allowing one translation to choose a subset in each of $r$ groups.
We then use $g$ moving apices, each of which selects a translate for an
entire set of $rp$ points.

\subsection{Turning support comparisons into translations}\label{sec:translation_conversion}
At a direction $w$ witnessing a strict sign pattern, we want the point associated to $a_j$ to
belong to the translate precisely when $h_Q(w+a_j)<h_Q(w)$.
The polar $Q^\circ=\{z:h_Q(z)\le1\}$ gives a fixed threshold, whereas
the threshold $h_Q(w)$ depends on the choice of direction. We obtain
all the required thresholds as horizontal sections of one pyramid.

\begin{lemma}[A pyramid over the polar]\label{lem:height}
Suppose $Q$ is a $D$-polytope with $0\in\interior Q$ and at most $F$
facets that realizes $p\ge1$ independent support differences along a
line as in~\eqref{eq:supportproperty}. There is a $(D+1)$-polytope $K$
with $0\in\interior K$ and at most $F+1$ vertices whose translates
strictly shatter $p$ fixed points. The required translation vectors
lie in a two-dimensional linear subspace.
\end{lemma}
\begin{proof}
For each $S\subseteq[p]$ choose $w_S=w_0+\tau_S u$ giving a negative
support difference for $j\in S$ and a positive difference for
$j\notin S$. Choose $H>0$ so large that $1-h_Q(w_S)>-H$ for all $S$.
Set
\begin{equation}\label{eq:heightpolytope}
 K=\{(z,h): h_Q(z)+h\le1,\quad h\ge-H\}.
\end{equation}
At every height $-H\le h<1$ the section is $(1-h)Q^\circ$ by positive
homogeneity. Since $0\in\interior Q$, we have $h_Q(z)>0$ for $z\ne0$,
so the only remaining nonempty section is the apex $(0,1)$.
The base is $(1+H)Q^\circ$ at height $-H$. A base vertex corresponds
to each facet of $Q$, since the vertex of $Q^\circ$ corresponding to
a facet $\ip{c}{x}\le1$ is $c$. Hence $K$ has at most $F+1$ vertices
and dimension $D+1$. Both inequalities are strict at the origin.

At height $1-h_Q(w_S)$ the section tests the inequality
$h_Q(z)\le h_Q(w_S)$. To use this section for all $p$ perturbations,
fix the points $z_j=(w_0+a_j,1)$ and put
$v_S=(\tau_Su,-h_Q(w_S))$. Testing $z_j$ in $K-v_S$ places
$z_j+v_S=(w_S+a_j,1-h_Q(w_S))$ at exactly the chosen height in $K$.
Thus
\begin{equation}\label{eq:translation}
 z_j\in K-v_S
 \quad\Longleftrightarrow\quad h_Q(w_S+a_j)\le h_Q(w_S)
 \quad\Longleftrightarrow\quad j\in S .
\end{equation}
Each included point satisfies both inequalities strictly. The points
are distinct because equal perturbations would always give equal
signs. All $v_S$ lie in the plane spanned by $(u,0)$ and $(0,1)$.
\end{proof}

Although the direction depends on one real parameter, the corresponding
translation vectors lie on a polygonal curve in the plane because their vertical
coordinate follows the support value. Along a straight line of translations,
the parameter values that include any one point would form an interval
by convexity. The $p$ membership tests would then give at most $2p+1$
distinct patterns.

\subsection{A fixed polytope for independent translations}\label{sec:replication}
Given $r$ copies of the points shattered by translates of $K$, we want
to choose a subset in each copy independently. We construct a larger
polytope in which one translation has a separate coordinate block for
each of the $r$ shifts. We embed $K$ only once, so its vertices
contribute only once to the count.

\begin{lemma}[Replication]\label{lem:replication}
Let $K\subset\R^a$ be an $a$-polytope with at most $N$ vertices. Suppose
its translates shatter $p$ fixed points using translation vectors in a
$q$-dimensional linear subspace $U$, $q\ge1$. For every integer $r\ge1$
there is a fixed polytope $K_r$ of dimension $a+(r-1)q+r$, with
$0\in\interior K_r$ and at most $N+r(q+1)$ vertices, whose translates
strictly shatter $rp$ fixed points.
\end{lemma}
\begin{proof}
Choose one shift $v_S\in U$ for each $S\subseteq[p]$, so that
$z_j+v_S\in K$ precisely when $j\in S$. Choose a $q$-simplex
$T\subset U$ containing every difference $v_S-v_{S'}$. This is possible
because the list of shifts is finite.

Split $\R^a=W\oplus U$. In $E=W\oplus U^r$ embed $K$ by
$\iota(w,u)=(w,u,\ldots,u)$. For $u\in U$ denote by $u[i]$ the
vector with $u$ in block $i$ and zeros elsewhere, and put
$T[i]=\{u[i]:u\in T\}$. The hull is
\[
 P=\conv\!\left((r\iota(K)\times\{0\})\ \cup
    \bigcup_{i=1}^r(rT[i]\times\{r e_i\})\right)
       \ \subseteq E\times\R^r .
\]
At auxiliary position $\mathbf1-e_h$, where $\mathbf1=(1,\ldots,1)$,
the $i$th auxiliary coordinate forces weight $1/r$ on $rT[i]$ for
$i\ne h$ and zero on $rT[h]$. The remaining $1/r$ is the weight on
$r\iota(K)$. Consequently the section, in its $E$-coordinates, is
\[
 \iota(K)+\sum_{i\ne h}T[i].
\]
For $r=1$ this is $\iota(K)$ itself.

Put $Y_{h,j}=(\iota(z_j),\mathbf1-e_h)$. Distinct groups have distinct
auxiliary positions and $\iota$ separates the points within a group.
For prescribed subsets $S_1,\ldots,S_r$ take
$V=(\sum_i v_{S_i}[i],0)$. This vector shifts each translation block
independently and leaves every group's auxiliary position fixed.
Projection onto $W$ and block $h$ maps the section onto $K$, since
it sends $\iota(K)$ to $K$ and every $T[i]$ with $i\ne h$ to zero.
The shifted point projects to $z_j+v_{S_h}$, giving the forward
implication in
\[
 Y_{h,j}+V\in P\quad\Longleftrightarrow\quad z_j+v_{S_h}\in K .
\]
For the converse, add $(v_{S_i}-v_{S_h})[i]\in T[i]$ to
$\iota(z_j+v_{S_h})$ for each $i\ne h$. This gives the first
coordinates of $Y_{h,j}+V$ in the designated section. Consequently
$P-V$ selects the desired subsets in all $r$ groups.

Differences within the simplices $T[i]$ span $U^r$, and differences
within $\iota(K)$ project onto a spanning set of $W$. Together they
span the $a-q+rq$ directions of $E$. The auxiliary positions
$0,re_1,\ldots,re_r$ span $r$ more affine dimensions. The hull thus
has dimension $a+(r-1)q+r$ and uses at most $N+r(q+1)$ vertices.
Translate the hull and the fixed test points together to put zero in
the interior. A sufficiently small dilation of the hull about zero
makes every included point interior in its realizing translate and
preserves all exclusions, since the list of tests is finite. This
gives $K_r$. We continue to write $Y_{h,j}$ for the recentered test
points. The same translation vectors $V$ apply.
\end{proof}

For the translation plane of Lemma~\ref{lem:height}, $q=2$ and the
auxiliary simplices $T[i]$ are triangles. Replication then adds $3r-2$
dimensions and at most $3r$ vertices, increasing the bound on vertex
excess by only two.

\subsection{Independent apices over a common base}\label{sec:commonbase}
We now fix the enlarged polytope $K_r$ and make $g$ copies of the
entire set of $rp$ points. To select a different translate on each
copy, put the base at height zero and an apex at $(-v,2)$.
The section halfway between them is $(K_r-v)/2$. Hence the horizontal
position of one apex can select any subset of the $rp$ points at half
scale. To use $g$ apices in the same hull we choose their auxiliary
positions as the vertices of a polytope.

\begin{lemma}[Independent apices]\label{lem:sharedbase}
Suppose translates of an $a$-polytope $B$ with at most $N$ vertices
shatter $n$ fixed points. Fix $g$ distinct points $\theta_1,\ldots,\theta_g$
in convex position whose affine hull is $\R^b$. The hulls of one fixed base
$B$ and $g$ independently moving apices shatter $gn$ fixed points in
dimension $a+b+1$, using at most $N+g$ vertices. One can take $b=g-1$
for every $g\ge1$, or $b=2$ for every $g\ge3$.
\end{lemma}
\begin{proof}
Use coordinates $(x,\theta,h)\in\R^a\times\R^b\times\R$, with $h$ the
height. Let $z_1,\ldots,z_n$ be the points shattered by translates
of $B$. Fix the base $B\times\{(0,0)\}$ and the points
$X_{i,j}=(z_j/2,\theta_i,1)$. For prescribed subsets $S_1,\ldots,S_g$
choose $v_{S_i}$ so that $z_j\in B-v_{S_i}$ precisely when $j\in S_i$.
Take
\[
 A_i=(-v_{S_i},2\theta_i,2),\qquad
 P=\conv\bigl((B\times\{(0,0)\})\cup\{A_1,\ldots,A_g\}\bigr).
\]
At height one a convex combination places total weight $1/2$ on the
apices and $1/2$ on the base. At auxiliary position $\theta_i$,
doubling the apex weights expresses $\theta_i$ as a convex
combination of $\theta_1,\ldots,\theta_g$. Extremality forces
all the apex weight onto $A_i$. The section at $(\theta_i,1)$
therefore has first coordinates $(B-v_{S_i})/2$.
It contains $X_{i,j}$ precisely when $z_j\in B-v_{S_i}$.

The base and the apices use at most $N+g$ vertices. The base spans
the first $a$ directions, and the projected vectors $(2\theta_i,2)$
span the remaining $b+1$ dimensions since the $\theta_i$ affinely span
$\R^b$. For $b=g-1$, take the vertices of a simplex (one point in
$\R^0$ when $g=1$). For $b=2$ and $g\ge3$, take
$\theta_i=(i,i^2)$. The functional with normal $(2i,-1)$
exposes $\theta_i$ uniquely, and any three of these positions affinely
span the plane.
\end{proof}

For $g\ge2$ the hull of the base and $A_i$ is an exposed face.
Indeed, choose $c$ uniquely exposing $\theta_i$ among the auxiliary
positions. The functional
$(x,\theta,h)\mapsto\ip c\theta-h\ip c{\theta_i}$ attains its
maximum zero precisely on this face. Thus the included points at these
positions lie on the boundary. A small dilation about an interior
point gives strict inclusions in the unrestricted class.
Section~\ref{sec:fixed} obtains strict inclusions with the base and
heights fixed.

Kupavskii's lower bound likewise uses shared base vertices and a point
chosen separately for each nonempty group~\cite[pp.~872--873]{Kupavskii}.
Nasz\'odi and Taschuk~\cite[Example~4]{NT} construct a three-dimensional
convex body whose translates shatter arbitrarily large finite sets.
In the finite construction at the start of the proof of Example~4, each subset of $m$
points is placed on its own translated parabola. The hull of these
copies uses at most $\sum_{S\subseteq[m]}|S|=m2^{m-1}$ points, and the
translations lie in a plane. Here $\ell$ words of length $m$ require
at most $\ell F_m$ facets for the four-dimensional pyramid and polygon
pairs, or at most $2\ell$ facets beyond the dimension for the simplex
pairs. In both cases the pyramid over the polar uses only planar
translations.

\FloatBarrier
\begin{proposition}[From $p$ comparisons to $grp$ points]\label{prop:accounting}
Suppose $Q$ is a $D$-polytope with $0\in\interior Q$ and at most $F$
facets, and realizes $p\ge1$ independent support differences along a line.
Let $r\ge1$ be an integer. Fix $g\ge1$ distinct points
$\theta_1,\ldots,\theta_g$ in convex position whose affine hull is
$\R^b$. For $g=1$ take $b=0$.
There is a fixed set of $grp$ points shattered in dimension $d_0$ by
polytopes with at most $v_0$ vertices, where
\begin{equation}\label{eq:accounting}
 d_0=D+3r+b,\qquad v_0=F+3r+g+1 .
\end{equation}
Each realizing polytope is the hull of one fixed base with at most
$F+3r+1$ vertices and $g$ independently moving apices. For every integer
$d\ge d_0$, adding $d-d_0$ pyramid vertices preserves the shattered set
and gives at most
\begin{equation}\label{eq:accounting_padded}
 d+(F-D)+(g-b)+1
\end{equation}
vertices in dimension $d$.
\end{proposition}
\begin{proof}
Lemma~\ref{lem:height} gives a $(D+1)$-polytope with at most $F+1$
vertices and a plane of translations. Applying Lemma~\ref{lem:replication}
with $q=2$ gives a fixed polytope $K_r$ of dimension $D+3r-1$ with
at most $F+3r+1$ vertices. Its translates shatter $rp$ points.
Use $K_r$ as the base in Lemma~\ref{lem:sharedbase}. The $g$ moving
apices add $b+1$ dimensions and at most $g$ vertices, and the point
count becomes $grp$. Finally, each successive pyramid adds one
dimension and one vertex while preserving the labels on its base
by~\eqref{eq:padding}. The resulting vertex bound in dimension $d$
is $v_0+d-d_0=d+(F-D)+(g-b)+1$.
\end{proof}

\subsection*{Two illustrations with a segment}

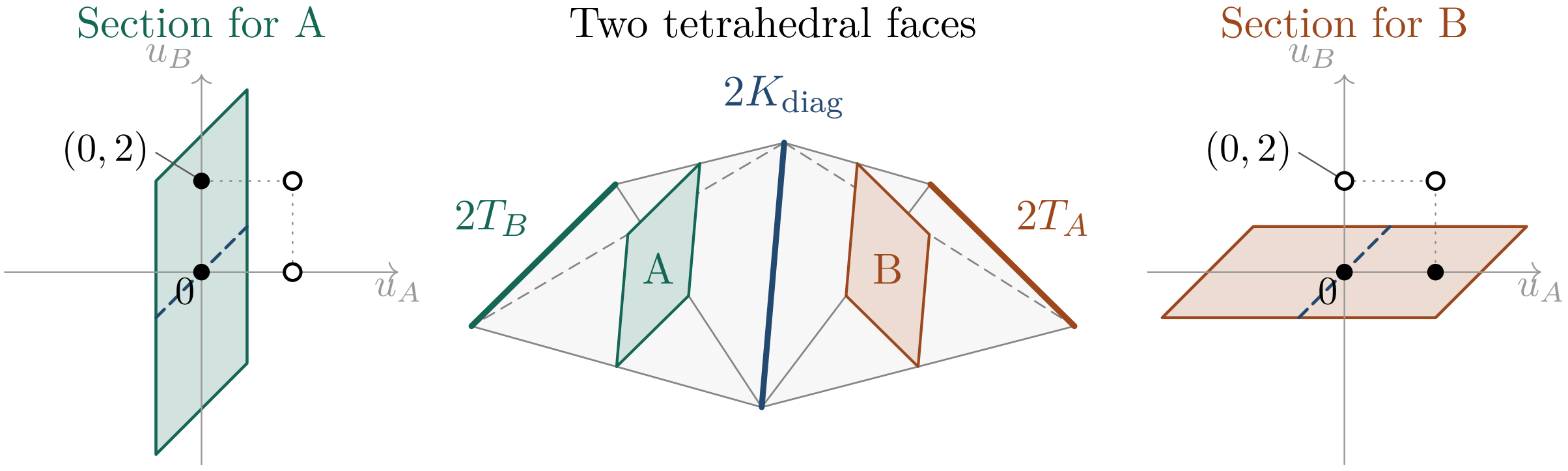
\begin{figure}[H]
\centering
\begingroup
\definecolor{repBlue}{RGB}{36,73,113}
\definecolor{repGreen}{RGB}{20,102,85}
\definecolor{repOrange}{RGB}{157,72,28}
\resizebox{\linewidth}{!}{%
\begin{tikzpicture}[x=1cm,y=1cm,font=\small,line cap=round,line join=round,
  tetedge/.style={black!48,line width=.45pt},
  testlabel/.style={font=\footnotesize,inner sep=1.5pt}]
  \node at (0,2.22) {Two tetrahedral faces};
  \node[text=repGreen] at (-5.08,2.22) {Section for A};
  \node[text=repOrange] at (5.08,2.22) {Section for B};

  \coordinate (d0) at (-.10,-1.20);
  \coordinate (d1) at ( .10, 1.15);
  \coordinate (g0) at (-2.68,-.48);
  \coordinate (g1) at (-1.40, .78);
  \coordinate (o0) at ( 1.40, .78);
  \coordinate (o1) at ( 2.68,-.48);
  \foreach \edgeA/\edgeB/\edgecolor in {g0/g1/repGreen,o1/o0/repOrange}{
    \fill[black!3] (d0)--(\edgeA)--(\edgeB)--(d1)--cycle;
    \draw[tetedge] (d0)--(\edgeA) (d0)--(\edgeB) (d1)--(\edgeB);
    \draw[tetedge,densely dashed] (d1)--(\edgeA);
    \draw[fill=\edgecolor!19,draw=\edgecolor,line width=.7pt]
       ($(d0)!.5!(\edgeA)$)--($(d0)!.5!(\edgeB)$)
       --($(d1)!.5!(\edgeB)$)--($(d1)!.5!(\edgeA)$)--cycle;
    \draw[\edgecolor,line width=1.5pt] (\edgeA)--(\edgeB);
  }
  \draw[repBlue,line width=1.5pt] (d0)--(d1);
  \node[repBlue,above=2pt] at (d1) {$2K_{\rm diag}$};
  \node[repGreen,above left=0pt] at ($(g0)!.52!(g1)$) {$2T_B$};
  \node[repOrange,above right=0pt] at ($(o0)!.48!(o1)$) {$2T_A$};
  \node[text=repGreen] at (-1.02,.03) {A};
  \node[text=repOrange] at (1.02,.03) {B};

  \foreach \cx/\direction/\tint in {-5.08/1/repGreen,5.08/2/repOrange}{
    \begin{scope}[shift={(\cx,0)},x=.405cm,y=.405cm]
      \ifnum\direction=1
        \path[fill=\tint!19,draw=\tint,line width=.75pt]
          (-1,-4)--(1,-2)--(1,4)--(-1,2)--cycle;
      \else
        \path[fill=\tint!19,draw=\tint,line width=.75pt]
          (-4,-1)--(-2,1)--(4,1)--(2,-1)--cycle;
      \fi
      \draw[black!40,->] (-4.32,0)--(4.32,0) node[below,testlabel] {$u_A$};
      \draw[black!40,->] (0,-4.22)--(0,4.34) node[above left,testlabel] {$u_B$};
      \draw[repBlue,densely dashed,line width=.8pt] (-1,-1)--(1,1);
      \draw[black!45,dotted] (0,2)--(2,2)--(2,0);
      \node[testlabel,below left] at (0,0) {$0$};
      \draw[black!65] (-1.00,2.62)--(-.12,2.08);
      \node[testlabel,anchor=east] at (-1.00,2.66) {$(0,2)$};
      \foreach \x in {0,2}{
        \foreach \y in {0,2}{
          \ifnum\direction=1 \let\testcoord\x\else \let\testcoord\y\fi
          \ifnum\testcoord=0 \fill[black] (\x,\y) circle[radius=2.1pt];
          \else \draw[black,fill=white,line width=.8pt] (\x,\y) circle[radius=2.1pt];\fi
        }
      }
    \end{scope}
  }
\end{tikzpicture}}
\endgroup
\caption{The two tetrahedral faces in the middle are drawn in separate
affine views, aligned along their shared edge $2K_{\rm diag}$. Their
opposite edges are $2T_B$ and $2T_A$. The outer panels show the
halfway sections in the same $(u_A,u_B)$ coordinates. Filled points
belong to the indicated section.}
\label{fig:replication}
\end{figure}

\begin{example}[Replicating a segment]
Take $K=[-1,1]$ and the point $z=0$, with shifts $0$ and $2$ for
inclusion and exclusion. For two copies, A and B, the proof of
Lemma~\ref{lem:replication} embeds $K$ as the diagonal segment
$K_{\rm diag}=\{(u,u):u\in K\}$ and uses $T=[-3,3]$.
Figure~\ref{fig:replication} shows the two sections at auxiliary
positions $(0,1)$ and $(1,0)$. The first adds the vertical segment
$T_B=\{0\}\times T$ to $K_{\rm diag}$, so it contains $(0,2)$.
The second adds the horizontal segment $T_A=T\times\{0\}$, so its
second coordinate lies in $[-1,1]$. Thus the shift $(0,2)$ selects
the copy of $z$ in A and excludes its copy in B.
\end{example}

\begin{figure}[H]
\centering
\begingroup
\newcommand{\TagSectionPanel}[5]{%
\begin{minipage}[t]{.245\linewidth}\centering
\begin{tikzpicture}[x=1.03cm,y=.96cm,font=\scriptsize]
  \path[use as bounding box] (-1.95,-2.40) rectangle (1.08,2.10);
  \path[fill=blue!9,draw=blue!60!black,thin]
    ({#3-.5},-1)--({#3+.5},-1)--({#4+.5},1)--({#4-.5},1)--cycle;
  \draw[black!40,densely dotted] (0,-1.51)--(0,1.25);
  \draw[black!38,densely dotted] (-1.75,-1)--(.85,-1);
  \draw[black!38,densely dotted] (-1.75,1)--(.85,1);
  \draw[blue!70!black,very thick] ({#3-.5},-1)--({#3+.5},-1);
  \draw[blue!70!black,very thick] ({#4-.5},1)--({#4+.5},1);
  \fill[black] (0,-1) circle[radius=.057];
  \fill[black] (0,1) circle[radius=.057];
  \node[right,inner sep=1pt] at (.11,-1.20) {$X_1$};
  \node[right,inner sep=1pt] at (.11,1.20) {$X_2$};
  \node[left,inner sep=1pt] at (-1.76,-1) {$-1$};
  \node[left,inner sep=1pt] at (-1.76,1) {$1$};
  \node[above] at (-1.76,1.31) {$\theta$};
  \draw[black!65,->] (-1.75,-1.51)--(.85,-1.51) node[right,text=black] {$x$};
  \foreach \t/\lab in {-1.5/{-\frac32},-.5/{-\frac12},0/{0},.5/{\frac12}}{
    \draw[black!65] (\t,-1.55)--(\t,-1.47);
    \node[below,inner sep=.6pt] at (\t,-1.57) {$\lab$};
  }
  \node at (-.40,1.93) {Labels $(#1,#2)$};
  \node at (-.40,-2.25) {$(v_1,v_2)=#5$};
\end{tikzpicture}
\end{minipage}%
}
\TagSectionPanel{0}{0}{-1}{-1}{(2,2)}\hfill
\TagSectionPanel{1}{0}{0}{-1}{(0,2)}\hfill
\TagSectionPanel{0}{1}{-1}{0}{(2,0)}\hfill
\TagSectionPanel{1}{1}{0}{0}{(0,0)}
\endgroup
\caption{The section at height one for each of the four choices
$(v_1,v_2)$. The lower and upper horizontal edges lie at auxiliary
positions $-1$ and $1$, respectively. The black dots mark the fixed
points $X_1,X_2$.}
\label{fig:tag_isolation}
\end{figure}
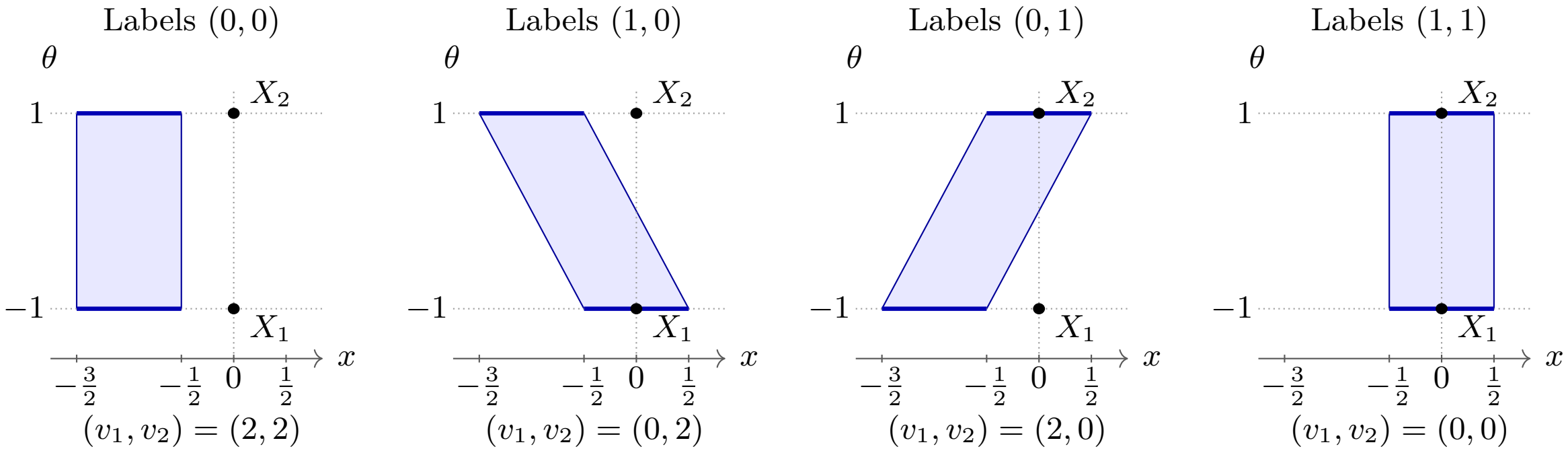

\begin{example}[Two apices over a segment]
Take the base $B=[-1,1]$, the point $z=0$, and auxiliary positions
$\theta_1=-1$ and $\theta_2=1$. At height one the section at
$\theta_i$ is the interval $(B-v_i)/2$. It contains $0$ for $v_i=0$
and equals $[-3/2,-1/2]$ for $v_i=2$. Choosing $v_1,v_2$ independently
gives the four subsets of $\{X_1,X_2\}$ shown in
Figure~\ref{fig:tag_isolation}, where $X_i=(0,\theta_i,1)$.
\end{example}

\FloatBarrier
\subsection{A worked example with eight shattered points}\label{sec:workedexample}

Take words of length $m=1$ and use $\ell=2$ pairs of triangles.
The first pair supplies one sign and the second supplies another.
We follow the pattern $(+,-)$ through the passage to two shattered
points, then use $r=2$ groups and $g=2$ apices to obtain eight points.

\emph{Two signs on a deformed product.}
For $m=1$ the two simplices in Lemma~\ref{lem:pair} are copies of
$\Delta=\conv(e_1,e_2,-\mathbf1)$. Order the two rows as $+,-$.
The perturbation on the first triangle is $q=(1,-1)/8$, and its
unperturbed direction is $w_1(s)=(39+2s,36+4s)$. At $s=1$ this
direction is $(41,40)$, so $e_1$ maximizes both before and after
adding $q$, giving increment $1/8$. At $s=2$ the direction is
$(43,44)$ and $e_2$ gives increment $-1/8$. On
$Q_A=\Delta\times\Delta$ the perturbation $(q,0)$ gives the same
increments. On the second triangle the direction is
$w_2(s)=w_1(s)+(s-1,s-2)/4$. Write the line on $Q_A$ as
$b+\tau u=(w_1(s),w_2(s))$ with $s=(3-\tau)/2$. The two signs are
now realized at $\tau=1$ and $\tau=-1$, respectively.

\begin{figure}[H]
\centering
\begin{tikzpicture}[x=8.4cm,y=16.3cm,font=\small,
  rowfill/.style={fill=blue!7},
  chosen/.style={draw=blue!65!black,line width=1.15pt},
  elsewhere/.style={draw=black!38,line width=.8pt},
  level/.style={draw=black!50,densely dashed,line width=.4pt},
  axis/.style={draw=black!64,thin,->}]
  \foreach \leftend/\rightend in {.875/1.125,1.875/2.125}{
    \path[rowfill] (\leftend,-.139) rectangle (\rightend,.105);
    \foreach \value in {-.015625,.015625}{
      \draw[level] (\leftend,\value)--(\rightend,\value);
    }
  }
  \draw[axis] (.827,-.139)--(2.19,-.139) node[right] {$t$};
  \draw[axis] (.827,-.139)--(.827,.122) node[above] {$D(t)$};
  \draw[black!25,dotted] (.827,0)--(2.125,0);
  \foreach \yy/\labeltext in {-.125/{-1/8},-.015625/{-1/64},.015625/{1/64},.09375/{3/32}}{
    \draw[black!65] (.822,\yy)--(.832,\yy);
    \node[left,inner sep=2pt,font=\footnotesize] at (.822,\yy) {$\labeltext$};
  }
  \foreach \xx/\labeltext in {.875/{7/8},1/{1},1.125/{9/8},1.5/{3/2},1.625/{13/8},1.875/{15/8},2/{2},2.125/{17/8}}{
    \draw[black!65] (\xx,-.141)--(\xx,-.137);
    \node[below,inner sep=2pt,font=\footnotesize] at (\xx,-.142) {$\labeltext$};
  }
  \draw[elsewhere] (1.125,-.03125)--(1.5,-.125)--(1.625,.09375)--(1.875,.03125);
  \draw[chosen] (.875,.03125)--(1.125,-.03125);
  \draw[chosen] (1.875,.03125)--(2.125,-.03125);
  \foreach \xx in {.9375,1.9375}{
    \fill[blue!65!black] (\xx,.015625) circle[radius=2.1pt];
  }
  \draw[blue!65!black,thin] (1.934,.019)--(1.86,.049)
    node[left,inner sep=1.5pt,font=\footnotesize] {$t=31/16$};
  \foreach \xx in {1.0625,2.0625}{
    \node[draw=blue!65!black,fill=white,rectangle,minimum size=4pt,
          inner sep=0pt,line width=.8pt] at (\xx,-.015625) {};
  }
  \foreach \xx/\rowindex/\newsign in {1/1/+,2/2/-}{
    \node[align=center,inner sep=1pt,font=\footnotesize] at (\xx,.077)
      {Row $a=\rowindex$\\new sign $\newsign$};
  }
  \node[right,inner sep=2pt,font=\footnotesize] at (2.125,.015625) {$\tau=+1$};
  \node[right,inner sep=2pt,font=\footnotesize] at (2.125,-.015625) {$\tau=-1$};
\end{tikzpicture}
\caption{Each shaded interval fixes the new sign. Within either interval
the dot gives the positive old sign ($64D(t)=1$) and the square gives
the negative old sign ($64D(t)=-1$).}
\label{fig:parameter_windows}
\end{figure}
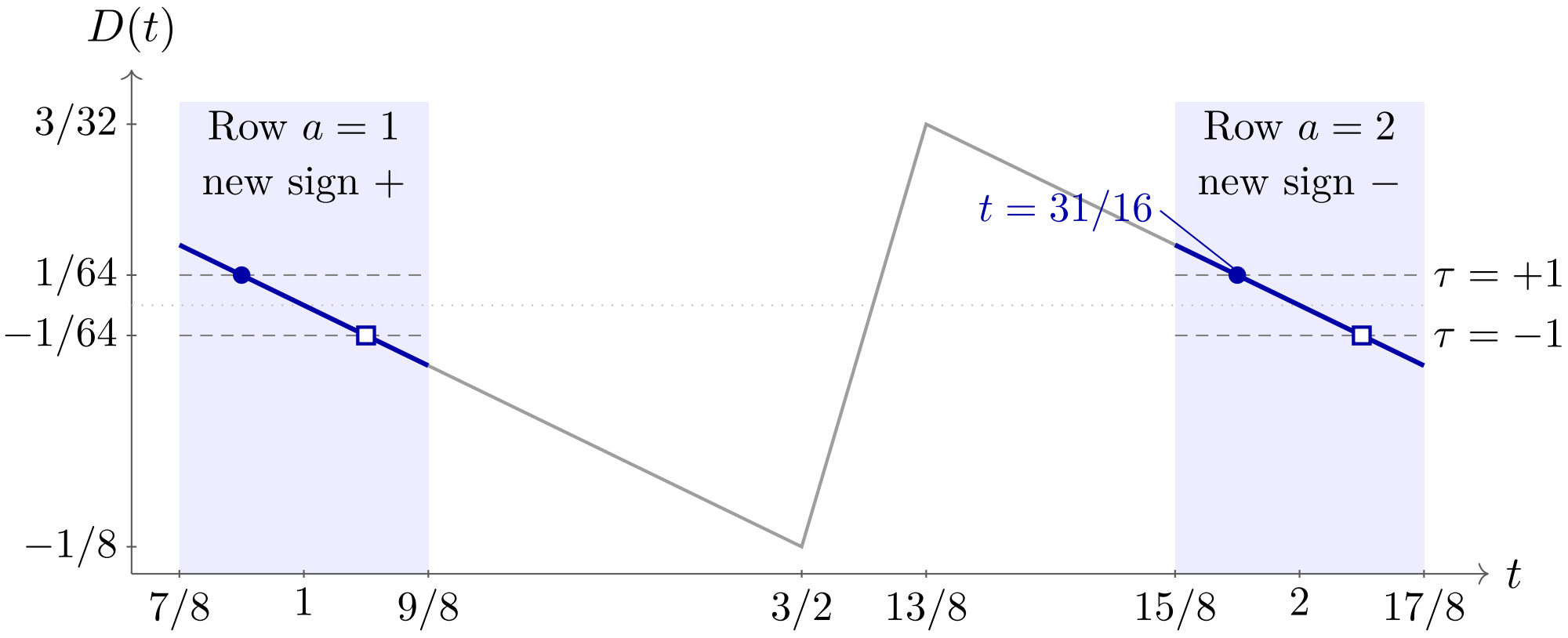

Adjoin a second pair by Lemma~\ref{lem:composition} with $T=64$ and
$\delta=1/1024$. Here $u=(-1,-2,-9/8,-17/8)$, so
$|\ip ux|\le25/4$ on $Q_A$ and $|\lambda(x)|\le25/64<1/2$.
The resulting polytope $Q$ has dimension eight and at most twelve
facets. Its line and two perturbations are
\begin{equation}\label{ex:twopairs}
 \begin{split}
 W(t)&=(\delta b,w_1(t),w_2(t))=W_0+tU,\\
 P_1&=(\delta(q,0),0,0),\qquad P_2=(0,q,0).
 \end{split}
\end{equation}
Every $t\in I_2$ gives a negative new sign. To recover the old
witness $\tau=1$, choose $t$ so that $64D(t)=1$. The difference $D(t)$ of the two unperturbed triangle supports
equals $-(t-2)/4$ on
$I_2$, so $t=31/16$ gives the prescribed pair of signs. At $t=33/16$ we are still in $I_2$,
but $64D(t)=-1$, so the old sign is now negative
(Figure~\ref{fig:parameter_windows}). A third pair could be adjoined
by using this entire eight-dimensional $Q$ as the old polytope, giving
all eight sign patterns in dimension twelve with at most eighteen facets.

\emph{Two points shattered by translates.}
Apply Lemma~\ref{lem:height} to $Q$. The pyramid $K$ over its polar
has dimension nine and at most thirteen vertices. The points are
$Z_j=(W_0+P_j,1)$, and the shift at parameter $t$ is
$v(t)=(tU,-h_Q(W(t)))$. Choose $H$ in~\eqref{eq:heightpolytope}
larger than $h_Q(W(t))$ at the four parameters in
Table~\ref{tab:two_point_translates}. Then $Z_j$ lies in $K-v(t)$
precisely when adding $P_j$ lowers the support at $W(t)$. Indeed, at height
$1-h_Q(W(t))$ the defining inequality of the pyramid is
$h_Q(W(t)+P_j)\le h_Q(W(t))$, and the two supports are distinct.
Thus $t=31/16$, which gives $(+,-)$, selects $Z_2$ alone.
Denote the four shifts by $v_1,\ldots,v_4$ in the order of the table.

\begin{table}[H]
\centering\small
\caption{The four choices on $Q$ and the subsets selected by translates of $K$.}
\label{tab:two_point_translates}
\begin{tabular}{@{}cccccc@{}}
\toprule
Choice & New row $a$ & Old parameter $\tau$ & $t$ &
 Signs for $P_1,P_2$ & Points in $K-v(t)$\\
\midrule
1 & 1 & $1$ & $15/16$ & $(+,+)$ & $\varnothing$\\
2 & 1 & $-1$ & $17/16$ & $(-,+)$ & $\{Z_1\}$\\
3 & 2 & $1$ & $31/16$ & $(+,-)$ & $\{Z_2\}$\\
4 & 2 & $-1$ & $33/16$ & $(-,-)$ & $\{Z_1,Z_2\}$\\
\bottomrule
\end{tabular}
\end{table}

\emph{Four points shattered by translates.}
The shifts $v_i$ lie in the plane spanned by $(U,0)$ and $(0,1)$.
With $r=2$, Lemma~\ref{lem:replication} embeds $K$ diagonally and
adds two triangles, one in each translation block. This gives a fixed
polytope $K_2$ of dimension $9+2+2=13$ with at most $13+2\cdot3=19$
vertices. Write $Y_{h,j}$ for the copy of $Z_j$ in group $h$.
A single shift $V_{i,i'}$ with $v_i$ in the first block and $v_{i'}$
in the second selects row $i$ in the first group and row $i'$ in the
second. For instance, $K_2-V_{3,2}$ contains exactly $Y_{1,2}$ and
$Y_{2,1}$ among the four points. Choosing the two rows independently
gives all sixteen subsets.

\emph{Eight points shattered over a common base.}
Keep $K_2$ fixed as the base and take auxiliary positions
$\theta_-=-1$ and $\theta_+=1$ in Lemma~\ref{lem:sharedbase}.
The eight points are
$X_{\pm,h,j}=(Y_{h,j}/2,\theta_\pm,1)$.
For example, put the two apices at $(-V_{3,2},-2,2)$ and
$(-V_{1,4},2,2)$. Their halfway sections have first coordinates
$(K_2-V_{3,2})/2$ at auxiliary position $-1$ and
$(K_2-V_{1,4})/2$ at position $1$. The hull therefore contains
precisely
\[
 X_{-,1,2},\quad X_{-,2,1},\quad X_{+,2,1},\quad X_{+,2,2}
\]
among the eight points. Each apex can use any of the sixteen choices
independently, so the hulls realize all $16^2=2^8$ subsets in dimension
$13+1+1=15$ with at most $19+2=21$ vertices.

\FloatBarrier
\section{Choosing the parameters}\label{sec:parameters}

Given $d$ and $s=k-d$, we seek choices of $\ell,m,r,g$ that make the
number $gr\ell m$ of shattered points large subject to the two bounds
in Proposition~\ref{prop:accounting},
\[
 d_0=D+3r+b\le d,\qquad v_0-d_0=(F-D)+(g-b)+1\le s.
\]
Table~\ref{tab:parametercounts} specializes these bounds to the two
choices of starting pair and auxiliary positions.

\begin{table}[htbp]
\centering\small
\begin{tabular}{@{}lll@{}}
\toprule
 & Two simplices & A $4$-polytope and a polygon\\
\midrule
Support dimension $D$ & $\ell 2^{m+1}$ & $6\ell$\\
Support facet bound $F$ & $D+2\ell$ & $\ell F_m$\\
Auxiliary dimension $b$ & $g-1$ & $2$\\
Dimension before padding $d_0$ & $D+3r+g-1$ & $6\ell+3r+2$\\
Fixed base vertices, at most & $D+2\ell+3r+1$ & $\ell F_m+3r+1$\\
Vertex excess, at most & $2\ell+2$ & $(F_m-6)\ell+g-1$\\
\bottomrule
\end{tabular}
\caption{Dimension and vertex bounds for $gr\ell m$ shattered points,
where $F_m=(2m+3)2^m-2$. Simplex positions allow $g\ge1$, and polygon
positions require $g\ge3$.}
\label{tab:parametercounts}
\end{table}

\subsection{Intermediate excess}\label{sec:intermediate}

Suppose $32\le s=k-d\le d$. We use simplex pairs and put the $g$
auxiliary positions at the vertices of a $(g-1)$-simplex. The bound
$2\ell+2$ on the excess is independent of $g$ and $r$. Thus $\ell$ can
be proportional to $s$. Each pair uses $2^{m+1}$ coordinates, so the
dimension available per pair determines the word length. We reserve
at most $d/8$ dimensions for the support polytope and at most $d/4$
for the $3r$ term, taking
\begin{equation}\label{eq:intermediateparameters}
 \ell=\left\lfloor\frac{s}{32}\right\rfloor,\qquad
 r=\left\lfloor\frac{d}{12}\right\rfloor,\qquad
 R=\frac{d}{8\ell},\qquad m=\left\lfloor\frac{\log R}{2}\right\rfloor .
\end{equation}
Here $\ell\ge1$ and $R\ge4d/s\ge4$, so $m\ge1$. Using
$\lfloor x\rfloor\ge x/2$ for $x\ge1$ gives $\ell\ge s/64$,
$r\ge d/24$ and
\begin{equation}\label{eq:nearm}
 m\ge\tfrac14\log R\ge\tfrac14\log(ed/s).
\end{equation}
The dimension of the support polytope lies within its allowance since
$2^{m+1}\le2\sqrt R\le R$, and hence
\begin{equation}\label{eq:intermediatedimension}
 D=\ell 2^{m+1}\le \ell R=d/8.
\end{equation}
Choose $g$ to make $d_0=d$. The first column of
Table~\ref{tab:parametercounts} gives
\begin{equation}\label{eq:intermediateapices}
 g=d-D-3r+1\ge 5d/8+1\ge d/2 .
\end{equation}
The resulting hull has at most $d+2\ell+2\le d+s/16+2\le d+s$ vertices.
Substituting the lower bounds on $g,r,\ell,m$ gives
\begin{equation}\label{eq:intermediatelower}
 V(d,d+s)\ge
 \frac d2\cdot\frac d{24}\cdot\frac s{64}\cdot\frac{\log(ed/s)}4
 =\frac{d^2s\log(ed/s)}{12288}.
\end{equation}
For $1\le s<32$ with $s\le d$, Corollary~\ref{cor:boundedexcess}
gives the same bound with the smaller denominator $3472$. Thus
\begin{equation}\label{eq:nearuniform}
 V(d,d+s)\ge\frac{d^2s\log(ed/s)}{12288}
 \qquad(d\ge4,\ 1\le s\le d).
\end{equation}
To compare with Theorem~\ref{thm:main}, use $d+s\le2d$ and
$\binom{d+s}{s}\le(e(d+s)/s)^s$. Since $\log(ed/s)\ge1$,
\[
 d(d+s)\log\binom{d+s}{s}
 \le2d^2s\log(2ed/s)\le4d^2s\log(ed/s).
\]
Consequently
\begin{equation}\label{eq:neartarget}
 V(d,d+s)\ge \frac{d(d+s)}{49152}\log\binom{d+s}{s}
 \qquad(d\ge4,\ 1\le s\le d).
\end{equation}

\begin{example}[The parameter choices for $d=64$ and $k=128$]
Equations~\eqref{eq:intermediateparameters} and~\eqref{eq:intermediateapices}
give $\ell=2$, $m=1$, $r=5$, and $g=42$. The first two choices give the
same eight-dimensional polytope $Q$ as in Section~\ref{sec:workedexample}.
Replication with five groups gives a common base of dimension $22$ with
at most $12+1+3\cdot5=28$ vertices. Its translates shatter ten points.
With $42$ apices this yields $420$ shattered points in dimension $64$
with at most $28+42=70$ vertices.
\end{example}

\subsection{Large excess}\label{sec:large}

Suppose $k\ge2d$, first with $d\ge64$. Each pair now consists of a
four-dimensional pyramid and a polygon. It uses six dimensions for any
word length $m$. The $g$ auxiliary positions are vertices of another
polygon, so they span a plane for any $g\ge3$. The dimension before
padding is therefore $6\ell+3r+2$, independent of $m$ and $g$.
We can choose $\ell$ and $r$ proportional to $d$ and use the vertex
allowance to choose $m$ and $g$. The $F_m$ facets allowed per pair
contribute to the vertex bound of the common base.

Put $R=k/d\ge2$ and take
\begin{equation}\label{eq:largeparameters}
 \ell=\left\lfloor\frac d{64}\right\rfloor,\qquad
 r=\left\lfloor\frac d6\right\rfloor,\qquad
 g=\left\lfloor\frac k3\right\rfloor,\qquad
 m=\left\lfloor\frac{\log(2R)}2\right\rfloor .
\end{equation}
We have $\ell,m\ge1$ and $4^m\le2R$. Since
$2m+3\le5m\le5\cdot2^{m-1}$, it follows that $F_m\le(5/2)4^m$.
Also $m\ge\tfrac14\log(2R)$ by the floor estimate, and
$\log(eR)\le2\log(2R)$. Thus
\begin{equation}\label{eq:largem}
 F_m\le5R,\qquad m\ge\tfrac18\log(eR).
\end{equation}

The dimension before the final pyramids satisfies
\begin{equation}\label{eq:largebudget}
 d_0=6\ell+3r+2\le 6d/64+d/2+2<d\qquad(d\ge64).
\end{equation}
Add $d-d_0$ pyramid vertices to reach dimension $d$.
By the last row of Table~\ref{tab:parametercounts} the resulting hull
has at most
\begin{equation}\label{eq:largepadding}
 d+(F_m-6)\ell+g-1
 \le d+5k/64+k/3\le175k/192<k
\end{equation}
vertices, using $d\le k/2$. Finally, $\ell\ge d/128$, $r\ge d/12$,
and $g\ge k/3-1\ge k/4$ since $k\ge128$. In particular $g\ge3$, as
required for the auxiliary polygon. By~\eqref{eq:largem} and
$\binom{k}{d}\le(ek/d)^d$,
\begin{equation}\label{eq:largelower}
 V(d,k)\ge
 \frac k4\cdot\frac d{12}\cdot\frac d{128}
     \cdot\frac{\log(ek/d)}8
 =\frac{kd^2\log(ek/d)}{49152}\ge\frac{dk}{49152}\log\binom{k}{d}.
\end{equation}

For $4\le d<64$ and $k\ge2d$, Proposition~\ref{prop:four} gives
$V(d,k)\ge k\log k/64$ from the four-dimensional construction and
$d-4$ pyramids. Here $\log(ek/d)\le\log k$ and $d^2\le63^2$, so
$dk\log\binom{k}{d}\le kd^2\log(ek/d)\le63^2 k\log k$. Hence
\begin{equation}\label{eq:boundeddimensiontarget}
 V(d,k)\ge \frac{dk}{254016}\log\binom{k}{d}.
\end{equation}
At $k=2d$ either subsection applies. Equations~\eqref{eq:neartarget},
\eqref{eq:largelower} and~\eqref{eq:boundeddimensiontarget} cover
all $d\ge4$ and $k\ge d+1$, and their largest denominator is
$254016<2^{18}$. For each labeling, slightly expanding its realizing
hull about an interior point makes every included point interior and
preserves all exclusions on the fixed finite set. This proves
Theorem~\ref{thm:main}.

\section{Low dimensions}\label{sec:low}

In the plane, the cyclic order of points in convex position determines
how many sides are needed to separate their two labels. In three dimensions
we obtain a lower bound by moving the vertices of a simplicial polytope.
We first record a lifting inequality. A pyramid keeps the labeling on its
base and lets us label two additional points by choosing its apex.

\begin{lemma}\label{lem:twoextra}
For $d\ge1$ and $k\ge d+1$,
\begin{equation}\label{eq:twopadding}
 V(d+1,k+1)\ge V(d,k)+2.
\end{equation}
\end{lemma}
\begin{proof}
Let $X\subset\R^d$ be shattered by $\cP_{d,k}$. For each $Y\subseteq X$, choose a realizing polytope $P_Y$ containing
a ball of radius $\rho_Y>0$ about $c_Y$. Keep $X$ at height zero.
The two new points are $(\pm\delta e_1,1)$, with
$0<2\delta<\min_Y\rho_Y$. The minimum is positive since $X$ is finite.

Use $P_Y$ as the base of a pyramid. An apex at height $1/2$ excludes
both new points. Using either new point as the apex includes just that
one. To include both, take the apex $(-c_Y,2)$. Its height-one section
has horizontal coordinates $(P_Y-c_Y)/2$, which contains the ball of
radius $\rho_Y/2$ about zero. Each of these choices leaves the
intersection with the base hyperplane equal to $P_Y$.
\end{proof}

Tak\'acs and Pataki~\cite[Theorem~3]{TP} give a $dk$ lower bound for
intersections of $k$ halfspaces by moving their bounding hyperplanes,
in a proof they credit to Istv\'an Pil\'aszy. We perturb the vertices instead.

\begin{lemma}\label{lem:local-vertices}
For $d\ge2$, arbitrarily small perturbations of the vertices of any
simplicial $d$-polytope with $k$ vertices strictly shatter a fixed set of
$dk$ points. In particular, $V(d,k)\ge dk$ for all $d\ge2$ and $k\ge d+1$.
\end{lemma}
\begin{proof}
At each vertex $v$ of the given polytope choose $d$ incident facets $F$
with independent outward unit normals $n_F$. They exist since the incident
facet hyperplanes intersect in $v$. For each chosen pair $(v,F)$ we will
fix a test point $q_{v,F}$ in the relative interior of $F$ close to $v$.

Given labels $s_{v,F}\in\{-1,1\}$, with $1$ denoting inclusion, choose the
unique vector $u_v$ satisfying $\ip{n_F}{u_v}=s_{v,F}$ for the $d$ chosen
facets at $v$. Write $q_{v,F}=\sum_{w\in F}\beta_w w$ in barycentric
coordinates on $F$, summing over its vertices. As $q_{v,F}$ approaches
$v$, the sum $\sum_{w\in F}\beta_w u_w$ tends to $u_v$. Since the
labelings are finite in number, we may fix distinct test points close
enough to their vertices that
\[
 s_{v,F}\Big\langle n_F,\sum_{w\in F}\beta_w u_w\Big\rangle>1/2
\]
for every labeling and every chosen pair.

Move each vertex $w$ to $w+t u_w$ for small $t>0$. The vertices of $F$
still span a facet $F(t)$, since all other vertices originally lay strictly
on its inner side. Its outward unit normal $n_F(t)$ tends to $n_F$.
The point $q_{v,F}+t\sum_{w\in F}\beta_w u_w$ lies on $F(t)$, so the
signed distance of the fixed test point from its hyperplane is
\[
 -t\Big\langle n_F(t),\sum_{w\in F}\beta_w u_w\Big\rangle .
\]
Thus a negative test point lies outside the hull. For a positive point,
consider the simplex spanned by $F(t)$ and the mean of all moved vertices.
At $t=0$ all its facet inequalities other than that of $F$ are strict at
$q_{v,F}\in\operatorname{relint} F$, and remain so by continuity. For
small $t>0$ the test point is therefore interior to the simplex and to
the hull. We can take $t$ arbitrarily small. For every $k\ge d+1$, the
hull of $k$ points in general position on the unit sphere is simplicial
and has $k$ vertices.
\end{proof}

\begin{proposition}\label{prop:low}
For $k\ge d+1$ in the respective dimensions,
\[
 V(1,k)=2,\qquad V(2,k)=2k+1,\qquad 3k\le V(3,k)\le8k-16.
\]
\end{proposition}
\begin{proof}
Intervals shatter two points on the line. Of three ordered points,
every interval containing the outer two contains the middle one.

For the planar identity, see Babai and Frankl~\cite[Exercise~7.4.8]{BF}
and the argument for intersections of halfplanes in Blumer et
al.~\cite[Example~3.2.2]{BEHW}. Every point of a set shattered by convex
sets must be a vertex of its convex hull, since the other points can
all be positive while that point is negative. On $2k+2$ such vertices
alternate the labels in cyclic order. A halfplane cuts off a single
cyclic interval and hence can exclude at most one negative vertex while
keeping all positive vertices. A polygon with at most $k$ edges cannot
exclude all $k+1$ negatives.

For the converse, take the vertices of a regular $(2k+1)$-gon. If there
are between three and $k$ positives (inclusive), their convex hull realizes the
labeling. A small triangle around a point, a thin triangle around a
segment, and a disjoint triangle handle one, two, and zero positives,
respectively. Suppose now that at least $k+1$ points are positive.
The negatives form $b\le k$ maximal cyclic blocks. For each block a
line through the interiors of the two edges bounding it cuts off the
entire block and keeps every positive point strictly on the other side.

If $b<k$, choose two of the retaining halfplanes, or all of them if
$b<2$. By Lemma~\ref{lem:simplexcompletion} their intersection
on this finite point set is realized strictly by a triangle.
Intersect the triangle with the remaining halfplanes. The resulting
bounded polygon has at most $3+\max\{0,b-2\}\le k$ edges and contains
each positive point in its interior. If $b=k$, all $k$ negatives are
isolated and there are $k+1$ positives. Cut off each negative by a line
perpendicular to its radius, sufficiently close to it to retain all other
vertices. Consecutive outward normals have angular gaps of two polygon
steps, except for one gap of three. The largest gap is
$6\pi/(2k+1)<\pi$ for $k\ge3$. Thus the normals positively span the
plane, and the $k$ retained halfplanes already bound a polygon.

Taking $d=3$ in Lemma~\ref{lem:local-vertices} gives $V(3,k)\ge3k$. Euler's formula bounds the number of
facets of a three-polytope with $k$ vertices by $2k-4$.
Dobkin and Gunopulos~\cite[Lemma~6]{DG} give the upper bound $4f$ for
intersections of $f$ halfspaces in the unit cube. One similarity places
any finite shattered set and its finitely many realizing polytopes
inside the cube, giving $V(3,k)\le4(2k-4)$.
\end{proof}

For tetrahedra, Dobkin and Gunopulos~\cite[p.~333, proof of Lemma~6 and Fig.~6]{DG} report
$14\le V(3,4)\le16$. Tak\'acs and Pataki~\cite[Theorem~6]{TP} describe
their $14$-point construction.

\section{A fixed base and prescribed heights}\label{sec:fixed}

The construction with moving apices used a common base, but its apices
were all placed at the same height. We now fix $\lfloor k/2\rfloor$ listed points
at height zero and prescribe a different positive height for each of
the others. Write
$B=\lfloor k/2\rfloor$ and $A=\lceil k/2\rceil$. List the prescribed
heights as $h=(h_1,\ldots,h_A)$ with $0<h_1<\cdots<h_A=H$.
Given a list $b=(b_1,\ldots,b_B)$ in $\R^{d-1}$, let
$\cF_{d,k}(b;h)$ consist of the $d$-dimensional hulls
\begin{equation}\label{eq:fixedfamily}
 \conv\bigl(\{(b_i,0):i\in[B]\}\cup
              \{(u_j,\lambda h_j):j\in[A]\}\bigr),
 \qquad u_j\in\R^{d-1},\quad \lambda>0 .
\end{equation}
We will use $\lambda=1$ for every realization in dimension $d\ge2$,
so the only choices there are the horizontal positions $u_j$. In
dimension one there are no horizontal coordinates, and the common
scale $\lambda$ allows the interval to vary. Some points in the
defining list may be redundant. A bottom point may occur more than
once, and the bottom face can have dimension smaller than $d-1$.

\begin{theorem}\label{thm:fixed}
Let $d\ge1$ and $k\ge d+1$, and let $0<h_1<\cdots<h_A$ be prescribed.
When $d=4$ and $k\ge16$, assume $h_j=64^j$ for $1\le j\le A$.
For each such $h$ there is a fixed list $b$ for which
\[
 2^{-21}V(d,k)\le\VC(\cF_{d,k}(b;h))\le V(d,k).
\]
For $d\ge4$, the same list satisfies
$\VC(\cF_{d,k}(b;h))\ge2^{-18}dk\log\binom{k}{d}$. In each dimension there is a fixed point set
of the asserted size for which every subset is realized with all included
points in the interior. For $d\ge2$, all these realizations use $\lambda=1$.
\end{theorem}

When $k=d+1$ and $d\ge4$, the realizing simplices have a common face
with $\lceil d/2\rceil$ vertices. For any distinct positive heights on
the remaining vertices they strictly shatter at least $d^2\log d/960$ points.

\subsection{Completing the list and obtaining interior points}\label{sec:heightcompletion}

Two issues arise when using the constructions of the preceding
sections. They may use fewer than $B$ fixed points or fewer than $A$
positive heights, and some included test points can lie on a proper
face of the hull.

\emph{Assigning heights and adding dimensions.}
In each construction one fixed nonzero linear functional vanishes on
the common base and takes distinct values from $h_1,\ldots,h_A$ on
the remaining points, including $H$ on the top point $a_*$.
A fixed linear change of coordinates makes this functional the last
coordinate. To add $a$ dimensions, embed $(x,h)$ as $(x,0,h)$ in
$\R^{d_0-1}\times\R^a\times\R$ and adjoin $(0,e_i,\eta_i)$ for
$i\in[a]$, with each $\eta_i$ either zero or an unused prescribed height.
These points add $a$ independent directions. Any representation of a point
in the old space gives weight zero to every new point, so the old
incidences persist. The heights $\eta_i$ are fixed for all labelings.

Suppose all realizing hulls use the same nonempty list of at most $N$
bottom points and one further point at each of the same $g$ distinct
prescribed heights, including $H$. The horizontal coordinates of those
$g$ points can vary. To reach dimension $d=d_0+a$ and fill the two
lists, it suffices that
\[
 N\le B,\qquad g\le A,\qquad N+g+a\le k.
\]
Place $a_0=\min\{a,B-N\}$ new points at height zero. There are
$a-a_0\le A-g$ left, so assign them distinct unused positive heights.
Use these same assignments for every labeling. After padding,
repeat a fixed bottom point $c$ to fill the remaining bottom
positions. For each missing height $h$, insert
$(1-h/H)c+(h/H)a_*$. This point already belongs to the hull and
has exactly height $h$.

\emph{Moving the point set into the interiors.}
Fix one realizing hull $P_Y$ for each subset $Y$ of a finite set $X$.
Suppose a point $c$ belongs to the interior of every $P_Y$. The common map
$x\mapsto(1-\delta)x+\delta c$, with $0<\delta<1$, moves each
$x\in Y$ into the interior of $P_Y$. Each $x\notin Y$ has positive distance
from $P_Y$, so a single sufficiently small $\delta$ preserves all
exclusions. This one injective map supplies a new fixed test set. It preserves
the defining list of each hull and hence all height constraints. If
padding adds dimensions, the finitely many original hulls contain a
common ball about $c$ in their original space. The hull of this ball
and the $a$ new fixed points has interior in the enlarged space and
lies in every padded hull, so we may perform the contraction there.

\subsection{Simplices with a common face}

The completion in Lemma~\ref{lem:simplexcompletion} allows the entire
simplex to change with the labeling. Here we keep one face fixed. Each
halfspace inequality will provide one coordinate in which to test
membership. The remaining coordinates specify a point by its barycentric
coordinates in an enclosing simplex and will determine the heights.

\begin{lemma}\label{lem:slacklift}
Suppose intersections of at most $f$ halfspaces strictly shatter a finite
$X\subset\R^r$, where $r,f\ge1$. Then simplices in $\R^{r+f+1}$
strictly shatter a fixed set of $|X|$ points. The simplices have a common
$f$-face at height zero. Given any $r+1$ distinct positive heights, one
fixed linear functional assigns them to the remaining vertices in every
realization.
\end{lemma}
\begin{proof}
Choose an $r$-simplex with vertices $\vartheta_0,\ldots,\vartheta_r$
containing $X$ in its interior. The barycentric vector $\beta(x)$ of a
point $x\in X$ has positive entries of sum one and determines $x$.
Place its image at $Q_x=(0,\beta(x))\in\R^f\times\R^{r+1}$.

Choose a realizing intersection for each $Y\subseteq X$. The
\emph{slack} of $\langle c,x\rangle\ge b$ is
$\langle c,x\rangle-b$. Its sign distinguishes strict satisfaction,
equality and violation. Collect these affine functions in a vector
$\sigma_Y(x)$ of length $f$, filling unused entries with positive
constants. Rescale all slacks by one positive constant so that
$\sum_j\sigma_{Y,j}(x)<1$ at every included point in every realization.
There are only finitely many such tests. The signs are preserved, hence
all entries are positive at $x\in Y$, and at least one is negative at
$x\notin Y$. Let $M_Y$ have columns $\sigma_Y(\vartheta_i)$.
Affineness gives $M_Y\beta(x)=\sigma_Y(x)$.

Give the barycentric coordinates weight $1/2$ in the defining inequality
of a simplex. Since their sum is one, this leaves the other half for the
scaled slacks. Take the fixed simplex and the invertible shear
\[
 J=\{(z,y)\ge0:\ \textstyle\sum_j z_j+\tfrac12\sum_i y_i\le1\},
 \qquad L_Y(z,y)=(z+M_Yy/2,y).
\]
Membership of the fixed point $Q_x$ in the varying simplex $L_Y^{-1}J$
is tested at $L_YQ_x=(\sigma_Y(x)/2,\beta(x))$. Its last coordinates
always contribute $1/2$ to the defining sum. For $x\in Y$, the first
coordinates are positive and contribute less than $1/2$, so membership is
strict. For $x\notin Y$, a negative first coordinate excludes the point.

Every shear fixes the $f$-face $y=0$ pointwise. Its vertices are
$(0,0)$ and $(e_j,0)$ for $j\in[f]$. The other vertices of $L_Y^{-1}J$
are $(-\sigma_Y(\vartheta_i),2e_i)$, one for each $0\le i\le r$.
Their $y$-coordinates are fixed. Thus
$\pi(z,y)=\tfrac12\sum_{i=0}^r\tau_i y_i$ assigns them the prescribed
heights $\tau_i$ and vanishes on the common face.
\end{proof}

For $d\ge8$ split the available dimension as $d=r+f+1$ with
$r=\lfloor d/2\rfloor$ and $f=\lceil d/2\rceil-1$. In
Lemma~\ref{lem:halfspaces} take $q=\lfloor d/8\rfloor$ and let $p$ be the
largest power of two at most $f$. Its $p$ halfspaces strictly shatter
$qp\log p/2$ points in $4q\le r$ coordinates. Extend points and normals
by zeros and apply Lemma~\ref{lem:slacklift}. The resulting simplex uses
$f+1=\lceil d/2\rceil\le B$ fixed vertices and
$r+1=\lfloor d/2\rfloor+1\le A$ positive heights, which we can choose
to include $H$. The inequalities $d\le8q+7\le15q$ and
$p\ge f/2\ge d/8$ give $q\ge d/15$. Also $\log p\ge(\log d)/4$,
using $p\ge2$ for $8\le d\le16$ and $\log p\ge\log d-3$ thereafter. Thus
\begin{equation}\label{eq:fixedsimplexcount}
 \frac{qp\log p}{2}\ge\frac{d^2\log d}{960}.
\end{equation}
At $k=d+1$ these vertices fill exactly the $B$ bottom and $A$ upper
positions. The lemma accepts every choice of distinct positive heights.
The small dimensions $4\le d\le7$ follow from the next construction.

\subsection{Realizations in the three excess ranges}

\begin{proof}[Proof of Theorem~\ref{thm:fixed}]
For the small-parameter cases we first shatter $A$ points in every
dimension $d\ge2$, with arbitrary distinct positive heights. List the
$k$ heights as $t_1,\ldots,t_k$, including the $B$ zeros. Choose
$w_i\in\R^{d-2}$ so that the points $p_i=(t_i^2,w_i,t_i)$ affinely
span $\R^d$. Indeed, zero and at least two distinct positive heights
occur, so the rows $(1)_i,(t_i)_i,(t_i^2)_i$ are independent by the
Vandermonde determinant. Since
$k\ge d+1$, the coordinates of the $w_i$ can extend these rows to
$d+1$ independent rows.

Use the positive-height points $p_i$ as the test set. Take a ball of
radius $\rho>0$ in the hull and fix $0<\varepsilon<\rho/2$. For each
point to be excluded, increase the first coordinate of its listed copy
by $\varepsilon$. At such a test point of height $h$, the functional
$(z,w,t)\mapsto z-2ht+h^2$ vanishes. Its value is $\varepsilon$ on
the moved copy and at least $(t_i-h)^2>0$ on every other listed point.
The hull therefore excludes this test point. Each point to be included
remains in the defining list. The support value in each unit direction
changes by at most $\varepsilon$, so the concentric ball of radius
$\rho/2$ lies in every realizing hull. Contraction toward its center
makes the inclusions strict.

For $k=d+1$ these hulls are simplices whose $B$ bottom vertices form a
common face. This proves the prescribed-height simplex bound for
$4\le d\le7$, since $d^2\log d/960<1$ there.

\emph{Bounded excess.}
For $d\ge4$ and $1\le s<32$ with $s\le d$, take a common-face simplex
from the preceding construction for $4\le d\le7$, or from
Lemma~\ref{lem:slacklift} and~\eqref{eq:fixedsimplexcount} for $d\ge8$.
Choose its upper heights to include $H$ and fill the unused positions in
the list. This preserves the strict realizations of at least
$d^2\log d/960$ points. Here $s\log(ed/s)\le62\log d$.

\emph{Assigning heights to the moving apices.}
For intermediate excess, $32\le s\le d$, use $\ell,r,m,D$ from
Section~\ref{sec:intermediate}. Of the $g_0=d-D-3r+1$ apices allowed
there, take $g=\min\{g_0,A\}$ and choose $g$ distinct prescribed
heights, including $H$. The auxiliary simplex vertices $\theta_i$ are
affinely independent, so the vectors $(2\theta_i,2)$ in
Lemma~\ref{lem:sharedbase} are linearly independent. One linear
functional on the auxiliary coordinates therefore assigns the chosen
heights to the apices. It vanishes on the base and is unaffected by the
horizontal choices for the apices.

For large excess, $k\ge2d$ and $d\ge64$, use $\ell,r,m,g$ from
Section~\ref{sec:large}. Given $g$ distinct prescribed heights
$\tau_i$, including $H$, take the auxiliary positions
$\theta_i=(\tau_i/2,\tau_i^2/2)$ in Lemma~\ref{lem:sharedbase}.
These $g\ge3$ points on a parabola are in convex position and span the
plane. The first auxiliary coordinate is then $\tau_i$ on apex $i$ and
zero on the common base.

\emph{Fitting the base and the apices into the prescribed lists.}
In the intermediate range the common base uses at most
$N=D+2\ell+3r+1$ vertices. Since $D\le d/8$, $2\ell\le s/16$, and
$3r\le d/4$,
\[
 N\le 3d/8+s/16+1\le(d+s)/2,
\]
so $N\le B$. The $g$ apices fit the upper list. Each of the $g_0-g$
omitted apices frees one dimension, so the number of dimensions to add
is $a=g_0-g$, giving $N+g+a=d+2\ell+2\le k$. We can therefore
complete the list as above. Since $g_0\ge d/2$ by~\eqref{eq:intermediateapices}
and $A\ge d/2$, we still have $g\ge d/2$, as required for the point
count in~\eqref{eq:intermediatelower}.

In the large-excess range the base uses at most $N=\ell F_m+3r+1$
vertices. The bounds $F_m\le5k/d$, $\ell\le d/64$, and $3r\le d/2$ give
\[
 N\le 5k/64+d/2+1\le21k/64+1\le k/2.
\]
Thus $N\le B$ and $g=\lfloor k/3\rfloor\le A$. With $a=d-(6\ell+3r+2)$,
the remaining inequality $N+g+a\le k$ follows from~\eqref{eq:largepadding}.
Completing the list preserves the point count in~\eqref{eq:largelower}.

\emph{Strict inclusions for the moving apices.}
In both constructions, dilating a hull can change its base and its
prescribed heights. We contract the test set toward a point interior
to every realizing hull.
Before padding, write the base as $K\times\{0\}$ and the apices for a
labeling $Y$ as $(v_{i,Y},w_i)$, where $w_i$ is independent of $Y$. Choose
$c\in\interior K$. For all sufficiently small $\eta>0$ with $g\eta<1$,
\[
 c_Y=\frac{c-\eta\sum_i v_{i,Y}}{1-g\eta}\in\interior K
\]
simultaneously for all $Y$, since the family is finite. Give weight
$1-g\eta$ to $(c_Y,0)$ and weight $\eta$ to each apex. The resulting
point $(c,\eta\sum_i w_i)$ is independent of $Y$. All the weights are positive, so a supporting hyperplane through
this point would contain every apex and $(c_Y,0)$. Since $c_Y$ lies in
the interior of $K$, the hyperplane would contain the whole base as well,
contradicting full dimension. The padding and contraction argument of
Section~\ref{sec:heightcompletion} now makes all inclusions strict in
dimension $d$ and preserves every exclusion.

\emph{Large excess in bounded dimension.}
Suppose $k\ge2d$ and $4\le d<64$. We need $k\log k/64$ points.
For $k<16$ this bound is below one, so the elementary construction
suffices. Assume $k\ge16$.

For $d=4$, take the first coordinate as height in Proposition~\ref{prop:four}.
The $p$ selected grid images have heights $64,\ldots,64^p$, one cap has
height $H=64^A$, and the other three are fixed at height zero.
Since $p+1\le A$, these hulls fit the lists and retain the strict
realizations of Lemma~\ref{lem:cap}.

For $5\le d<64$, let $p$ be the largest power of two at most $A-4$.
In Lemma~\ref{lem:cap} take $R=64^{p+1}$ and list the $p$ selected grid
images and the four caps as $v_1,\ldots,v_{p+4}$. Their hull is $C_\omega$.
Choose $p+4$ prescribed heights $\tau_i$, including $H$, once for all
$\omega$. In $\R^5$ form
\[
 L_\omega=\conv\bigl(\{0\}\cup
            \{(\tau_i v_i,\tau_i):1\le i\le p+4\}\bigr).
\]
For $0<t<\min_i\tau_i$ the height-$t$ section is $tC_\omega\times\{t\}$.
Indeed, convex weights $\beta_i$ in $C_\omega$ give weights
$t\beta_i/\tau_i$ on the upper points with the remainder at the origin.
Conversely, upper weights $\alpha_i$ in this section satisfy
$\sum_i\alpha_i\tau_i=t$, giving weights $\alpha_i\tau_i/t$ in $C_\omega$.
Thus the fixed test points $(tP_j,t)$ have the grid labels.

A short step inward from the common cap facet, starting in its relative
interior, gives $c$ interior to every $C_\omega$ by finiteness. The
section formula near $t$ makes $(tc,t)$ interior to every $L_\omega$.
Adding $d-5$ independent bottom points uses $d-4\le B$ bottom and
$p+4\le A$ upper points in all. Complete the lists and obtain strict
inclusions as in Section~\ref{sec:heightcompletion}. Since
$p>(A-4)/2\ge k/8$ and $\log p\ge\log k-3\ge(\log k)/4$, this gives
$(p/2)\log p\ge k\log k/64$ points.

For $d\ge4$ and $s\le d$, the bounded- and intermediate-excess estimates
give at least $d^2s\log(ed/s)/59520$ points. The binomial estimate in
Section~\ref{sec:intermediate} gives at least
$d(d+s)\log\binom{d+s}{s}/238080$ points. For $k\ge2d$ we obtained the
bounds in~\eqref{eq:largelower} and~\eqref{eq:boundeddimensiontarget}.
All three denominators are below $2^{18}$, giving the claimed bound
$2^{-18}dk\log\binom{k}{d}$, which is at least $2^{-21}V(d,k)$ by
Theorem~\ref{thm:main}. For $d=2,3$, the elementary bound $A\ge k/2$
suffices by Proposition~\ref{prop:low}. In dimension one the nested
intervals $[0,\lambda H]$ strictly shatter one point at any positive
coordinate and have VC-dimension one, while $V(1,k)=2$. The upper bound
follows from $\cF_{d,k}(b;h)\subseteq\cP_{d,k}$ for every $b$ and $h$.
\end{proof}

\subsection*{Acknowledgements}
Generative-AI tools were used during exploratory development and editorial preparation of this draft. The authors take responsibility for all mathematical statements and references.

\bibliographystyle{abbrvnat}

\bibliography{VC_poly_d_k}

\end{document}